\documentclass[twocolumn]{aastex701}
\usepackage{url} 
\usepackage{xcolor}
\newcommand{\rev}[1]{#1}
\graphicspath{{./}}

\begin{document}
\title{\large Constraining the High-mass End of the Stellar Mass Function at $z\sim2$ with a Wide-area Euclid Q1 Sample of Massive Red Galaxies}

\author[0000-0003-0202-0534]{Cheng Cheng}
\affiliation{Chinese Academy of Sciences South America Center for Astronomy (CASSACA), National Astronomical Observatories, CAS (NAOC), Beijing 100101, People's Republic of China; chengcheng@nao.cas.cn}
\email{chengcheng@nao.cas.cn}
\affiliation{Centro Conjunto China-Chile de Astronom\'ia (CCJCA), Departamento de Astronom\'ia, Universidad de Chile, Camino el Observatorio 1515, Las Condes, Santiago, Chile}
\affiliation{CAS Key Laboratory of Optical Astronomy, National Astronomical Observatories, Chinese Academy of Sciences, Beijing 100101, People's Republic of China}

\author[0000-0001-6511-8745]{Jia-sheng Huang}
\affiliation{Chinese Academy of Sciences South America Center for Astronomy (CASSACA), National Astronomical Observatories, CAS (NAOC), Beijing 100101, People's Republic of China; chengcheng@nao.cas.cn}
\affiliation{Centro Conjunto China-Chile de Astronom\'ia (CCJCA), Departamento de Astronom\'ia, Universidad de Chile, Camino el Observatorio 1515, Las Condes, Santiago, Chile}
\email{jhuang@nao.cas.cn}

\author[0000-0001-7592-7714]{Haojing Yan}
\affiliation{Department of Physics and Astronomy, University of Missouri, Columbia, MO65211, USA}
\email{yanha@missouri.edu}

\author[0000-0002-9593-8274]{Weichen Wang}
\affiliation{Chinese Academy of Sciences South America Center for Astronomy (CASSACA), National Astronomical Observatories, CAS (NAOC), Beijing 100101, People's Republic of China; chengcheng@nao.cas.cn}
\affiliation{Centro Conjunto China-Chile de Astronom\'ia (CCJCA), Departamento de Astronom\'ia, Universidad de Chile, Camino el Observatorio 1515, Las Condes, Santiago, Chile}
\affiliation{CAS Key Laboratory of Optical Astronomy, National Astronomical Observatories, Chinese Academy of Sciences, Beijing 100101, People's Republic of China}
\email{weichen.wang@das.uchile.cl}

\author[]{Yaru Shi}
\affiliation{Chinese Academy of Sciences South America Center for Astronomy (CASSACA), National Astronomical Observatories, CAS (NAOC), Beijing 100101, People's Republic of China; chengcheng@nao.cas.cn}
\affiliation{National Astronomical Observatories, Chinese Academy of Sciences, Beijing 100101, People's Republic of China}
\email{syr@nao.cas.cn}

\begin{abstract}

We present a study of massive red galaxies at cosmic noon ($z\sim2$) using Euclid Quick Release 1 near-infrared imaging in the North Ecliptic Pole field. A simple $Y-J$ and $J-H$ color selection isolates galaxies whose Balmer/4000 Å break falls between the $Y$ and $J$ bands, targeting the progenitors of today's most massive quiescent systems. Combined with deep optical and mid-infrared data, we construct a stellar mass function over a large cosmological volume, reaching the rare high-mass regime where pencil-beam surveys are limited by small-number statistics and cosmic variance. Our measurements agree well with the massive end of the quiescent stellar mass function from deeper multi-wavelength catalogues, confirming that the simple Euclid selection captures the same dominant population. The wide survey area significantly reduces statistical uncertainties and provides a more robust census of galaxies with \rev{$M_\star \gtrsim 10^{11}\,M_\odot$} at $z\sim2$. Far-infrared detections indicate that dusty star-forming contaminants are not a major concern. A radial neighbor-count analysis further shows that the most massive galaxies ($\log M_\star/M_\odot>11$) have an excess of similarly red neighbor galaxies on halo-like scales ($\lesssim 75$ kpc), suggesting that environmental assembly is already underway at $z\sim2$. These results highlight the power of wide-field space-based near-infrared surveys to bridge the gap between ultra-deep fields and statistically meaningful samples of rare objects. Future Euclid data releases, with complementary ground- and space-based observations, will sharpen constraints on the assembly and quenching of the most massive galaxies at early cosmic times.

\end{abstract}


\section{Introduction}
Understanding the assembly of stellar mass and the quenching of star formation in the most massive galaxies is a central problem in galaxy evolution \citep[e.g.,][]{Peng10,Man18, 2019Natur.572..211W, 2007ApJ...665..265F}. In particular, a key question is when and how galaxies with $\log(M_\star/M_\odot)\gtrsim 11$ formed the bulk of their stars and subsequently transitioned into quiescent systems \citep{2026arXiv260612156W}. Massive red galaxies at high redshift provide a direct view of this transformation, capturing systems that have already assembled substantial stellar mass but whose structural and demographic properties have not yet fully converged to those of present-day early-type galaxies \citep[e.g., ][]{2011MNRAS.413..813C, 2014ApJ...795..158M, 2016ApJS..223...29V}.

The redshift interval $z\sim1.5$--3 (referred to as ``cosmic noon'') is especially important in this context. It spans the epoch near the peak and subsequent decline of the cosmic star-formation rate density \citep{Madau14}, and is widely considered the period during which the progenitors of today's massive quiescent galaxies formed most of their stars and underwent rapid quenching \citep{Marchesini09,Muzzin13,Davidzon17}. Observations at these redshifts therefore provide a critical opportunity to study the abundance and stellar masses of massive red galaxies only $\sim$2--3\,Gyr after the Big Bang.

However, a major observational challenge is that such systems are intrinsically rare, with number densities of only $\sim10^{-5}$\,Mpc$^{-3}$\,dex$^{-1}$ at $\log(M_\star/M_\odot)\sim11$. Identifying statistically useful samples therefore requires not only sufficient photometric depth, but also very large survey volumes. Recent deep surveys, especially with the \textit{James Webb Space Telescope} (JWST), have transformed our view of massive galaxies at early cosmic times, pushing both photometric and spectroscopic studies of quiescent systems to $z>3$ and even beyond \citep[e.g.,][]{Carnall23,Valentino23,Nanayakkara24, 2025ApJ...988L..35W, 2026ApJS..285....1S, 2026arXiv260630802X}. However, these ultra-deep surveys remain limited to small sky areas, and therefore suffer from strong cosmic variance and limited statistics at the massive end of the stellar mass function (SMF). As a result, the abundance of the rarest massive galaxies is still poorly constrained observationally, leaving significant uncertainty in theoretical models and simulations regarding when and how the most massive galaxies formed and quenched \citep{Weaver22}.

Wide-field imaging surveys offer a complementary route to identifying rare massive galaxies over large cosmological volumes. Classical techniques such as $BzK$ \citep{Daddi04} and rest-frame $UVJ$ classification \citep{2005ApJ...624L..81L,Williams09, 2026A&A...708A.104E} have been highly successful in isolating evolved or quiescent galaxy populations, but they generally require deep multi-band optical and near-infrared photometry, including measurements in the blue bands to constrain the rest-frame UV continuum. A simpler alternative is to select galaxies through very red observed near-infrared colors, which trace the Balmer/4000\,\AA\ break at high redshift \citep[e.g., ][]{1999A&A...349..751S,2004ApJ...616...63Y,2005ApJ...624L...9T,2007ApJ...654L.107B,2009ApJ...706L.173B,2011ApJ...742L..13H,2016ApJ...816...84W,2026A&A...711A..84W}. In practice, however, the statistical power of such selections has long been limited by the scarcity of sufficiently deep near-infrared imaging over very large areas.

The observational landscape has changed substantially with the advent of deep, wide-field imaging surveys. Rather than being limited to ultra-deep pencil-beam fields, it is now possible to search for rare massive galaxies over much larger cosmological volumes \citep{2019ApJ...873..111I, 2025A&A...697A...1E, 2026SCPMA..6939501C}. The Hyper Suprime-Cam survey \citep{2018PASJ...70S...8A, 2019PASJ...71..114A, 2022PASJ...74..247A} has made this strategy practical, enabling simple color selections to be applied to statistically powerful samples over wide areas. 

A clear example was presented in \citet{Xu20}, where massive red galaxies at $z\sim1.2$ were efficiently selected using a simple optical color--magnitude criterion. The red optical color identifies sources with a prominent spectral break between the relevant bands, most commonly produced by the 4000\,\AA\ break at $z\sim1.2$.
Although in principle the 2640\,\AA\ break \citep{1997ApJ...484..581S, 2004Natur.430..184C, 2008A&A...482...21C} or the Lyman break in higher-redshift galaxies \citep{1996ApJ...462L..17S} could produce similar red colors, the bright magnitude cut preferentially selects intrinsically massive galaxies at lower redshift and suppresses contamination from such higher-redshift interlopers. In particular, at $z\sim2$ this break falls between the $Y$ and $J$ bands, making red $Y-J$ colors a natural signature of evolved galaxies at these redshifts. However, since at $z\gtrsim1.5$ the Balmer/4000\,\AA\ break shifts out of the optical and into the near-infrared, extending this idea to higher redshift requires wide-area near-infrared imaging. 

The \textit{Euclid} mission \citep{Laureijs11,Euclid24,2025A&A...697A...1E} dramatically expands the discovery space for high-$z$ massive galaxies. 
Its Near-Infrared Spectrometer and Photometer (NISP) delivers uniform, space-based $Y$, $J$, and $H$ imaging over unprecedented areas, exactly the wavelength coverage needed to identify galaxies whose Balmer/4000\,\AA\ break falls between the $Y$ and $J$ bands at $z\sim2$. The Quick Release 1 (Q1) data \citep{2025arXiv250315302E} in the North Ecliptic Pole field therefore provide an ideal data set for applying this selection over a wide cosmological volume. When supplemented by deep optical imaging from Hyper Suprime-Cam and mid-infrared data from \textit{Spitzer}/IRAC, these data provide a powerful basis for selecting a large sample of massive red galaxy candidates and deriving their photometric redshifts and stellar masses.

In this paper, we use the \textit{Euclid} Q1 data in the North Ecliptic Pole field to select massive red galaxies at $z\sim2$ and to measure their stellar mass function, with the goal of constraining the massive end of the SMF over a much larger area than has previously been possible in deep-field studies. Throughout this paper, we assume a flat $\Lambda$CDM cosmology with $H_0=70$\,km\,s$^{-1}$\,Mpc$^{-1}$, $\Omega_m=0.3$, and $\Omega_\Lambda=0.7$. All magnitudes are given in the AB system \citep{Oke83}.

\section{Data and Sample Selection}

\subsection{Color Selection Motivation}

\begin{figure*}[htbp]
\centering
\includegraphics[width=0.9\textwidth]{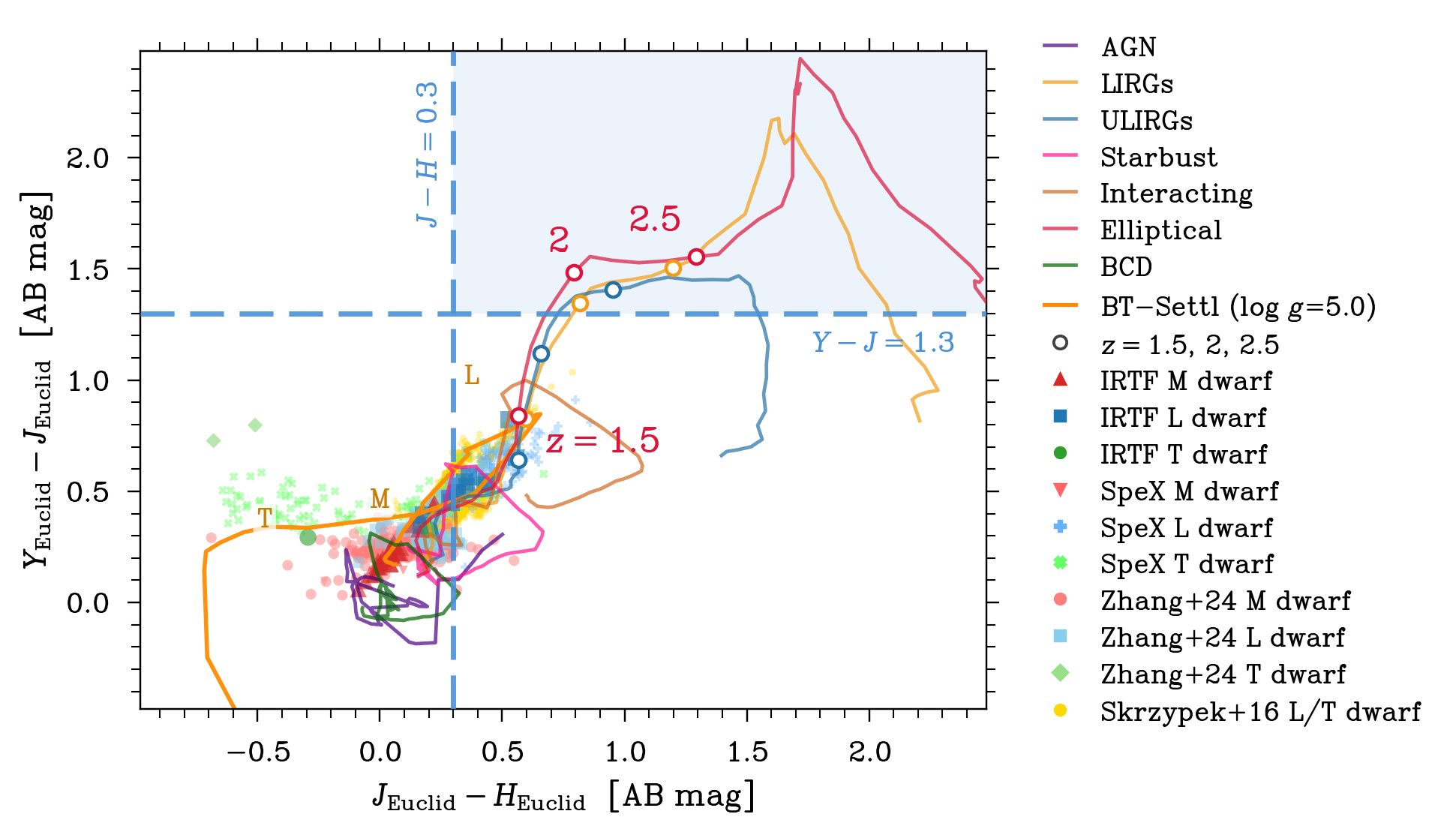}
\caption{
$J_{\rm Euclid} - H_{\rm Euclid}$ vs. $Y_{\rm Euclid} - J_{\rm Euclid}$ 
color–color diagram in the Euclid NISP AB system. Thin colored curves show the redshift evolution ($z = 0$–$5$) of galaxy SED templates from the SWIRE template library \citep{2007ApJ...663...81P}. For the three templates with the highest peak $Y-J$, \rev{open circles mark $z = 1.5$, 2, and 2.5. The dashed lines and the shaded region mark the full two-dimensional selection criteria, $Y-J>1.3$ and $J-H>0.3$, chosen to select massive red galaxies at $z \sim 2$.} Observed M, L, and T dwarfs from the IRTF Spectral Library \citep{2005ApJ...623.1115C, 2009ApJS..185..289R}, the SpeX Prism Library \footnote{\url{https://cass.ucsd.edu/~ajb/browndwarfs/spexprism/index.html
}}, the ultra-cool dwarf catalog from $Euclid$ Deep Fields \citep{2024A&A...686A.171Z}, and the brown dwarf sample from \citet{2016A&A...589A..49S} are overplotted: the IRTF and SpeX colors are derived directly from the spectra, while the survey photometry of the \citet{2024A&A...686A.171Z} and \citet{2016A&A...589A..49S} samples is transformed to Euclid AB with the BT-Settl models. The orange curve shows the BT-Settl model sequence ($\log g=5.0$, $T_{\rm eff}=400$--4000\,K), with the M, L, and T spectral types marked along it.
\label{fig:dwarf}}
\end{figure*}

To motivate our color selection, we derive template tracks in the Euclid NISP $Y-J$ versus $J-H$ plane for a range of stellar and galaxy spectral energy distribution (SED) templates. Figure~\ref{fig:dwarf} shows the resulting color--color diagram. For galaxies, we plot the redshift evolution over $z=0$--5 of representative templates, including an elliptical galaxy, an Sbc template, and several dusty star-forming templates from the SWIRE library \citep{2007ApJ...663...81P}. We also show the colors of M, L, and T dwarfs from the IRTF and SpeX spectral libraries \citep{2005ApJ...623.1115C,2009ApJS..185..289R} and from the $Euclid$ Deep Fields \citep{2024A&A...686A.171Z} and UKIRT/WFCAM \citep{2016A&A...589A..49S} dwarf catalogs, together with a BT-Settl model sequence \citep{2012RSPTA..370.2765A}, to understand the potential contamination by cool stars.

The main result is that dusty or evolved galaxy templates enter the region defined by $Y-J>1.3$ and $J-H>0.3$ at $z\approx1.5$--2.5, when the Balmer/4000\,\AA\ break shifts between the Euclid $Y$ and $J$ bands. By contrast, the stellar sequences lie outside this region: all observed dwarfs and the BT-Settl models have $Y-J<1.3$ (the reddest observed dwarfs reach only $Y-J\approx1.04$). Most of the stellar locus lies at $J-H\lesssim0.3$, owing to the strong molecular absorption features in cool-dwarf spectra. We therefore adopt $Y-J>1.3$ and $J-H>0.3$ as the basis of our red-galaxy selection.

\begin{figure*}[htbp]
\centering
\includegraphics[width=0.9\textwidth]{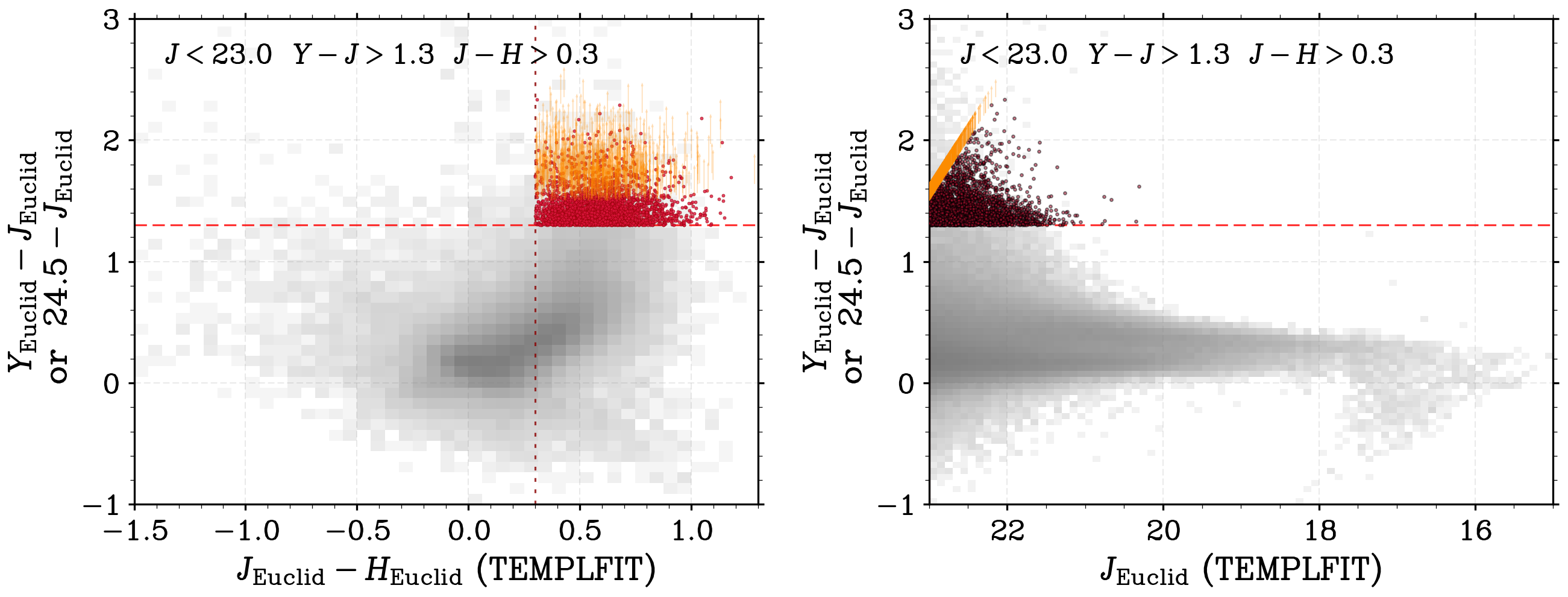}
\caption{
$Y-J$ versus $J-H$ color--color diagram for the Euclid Q1 NEP catalog in the region with Decl.${}\ge64\arcdeg$.
The grayscale background shows 200,000 randomly selected clean sources from the parent catalog.
Red points mark the $Y$-bright selected sample ($Y<24.5$, $Y-J>1.3$, $J-H>0.3$, $J<23.0$, $J_{\rm SNR}\ge5$), while orange arrows show $Y$-faint candidates ($Y\ge24.5$, $24.5-J>1.3$).
Dashed lines indicate the selection boundaries.
The right panel shows $J$ magnitude versus $Y-J$ color for the same sources.
\label{fig:selection}}
\end{figure*}

\subsection{Euclid Q1 NEP Catalog and Selection Criteria}

Our parent sample is drawn from the Euclid Q1 source catalog, which provides NISP  photometry in the $Y$, $J$, and $H$ bands together with source-classification and quality flags. We make use of the TEMPLFIT magnitudes \citep{2015A&A...582A..15M, 2016A&A...595A..97M} in this work, which provide more reliable photometry for extended sources\footnote{\url{https://euclid.esac.esa.int/dr/q1/expsup/Ch15.S2.SS3.html}} \citep{2025arXiv250315305E}. We restrict the analysis to the region with Decl.${}\ge64\arcdeg$, where uniform HSC coverage is available, yielding an effective area of 22.60\,deg$^2$. The area is computed from the spherical convex hull of the selected sources.

To focus on the massive galaxy population at $z\sim2$, we also impose a bright cut in the Euclid $J$ band. At $z\sim 2$, the observed $J$ band probes the rest-frame optical, approximately corresponding to the $G$ band. For typical mass-to-light ratios, galaxies with $\log(M_\star/M_\odot)\sim10.5$ are expected to have $J\sim23$ AB at $z\sim2$. We therefore adopt $J<23.0$ AB mag, which should retain the bulk of the massive population of interest while minimizing incompleteness near the survey limit. This threshold is approximately 2 mag brighter than the nominal Euclid Q1 depth, and is well above the regime where photometric incompleteness becomes important.

Candidate red galaxies are selected using the following criteria:
\begin{itemize}
    \item {\bf Source quality:} sources flagged as spurious ({\tt SPURIOUS\_FLAG}=1) are excluded. Objects with {\tt POINT\_LIKE\_PROB}$>0.96$, {\tt DET\_QUALITY\_FLAG}=0, and {\tt SPURIOUS\_FLAG}=0 are classified as stars and removed \citep{2025arXiv250315305E}.
    \item {\bf $J$-band significance:} $J_{\rm SNR}\ge5$, computed from the TEMPLFIT flux and flux uncertainty.
    \item {\bf $J$-band limit:} $J_{\rm TEMPLFIT}<23.0$.
    \item {\bf $J-H$ color:} $J-H>0.3$.
    \item {\bf $Y-J$ color:} for sources with $Y<24.5$, we require $Y-J>1.3$; for sources fainter than the nominal $Y$-band depth ($Y\ge24.5$), we instead require the lower limit $24.5-J>1.3$.
\end{itemize}

The rationale for these cuts is as follows. The primary selection criterion, $Y-J>1.3$, is designed to identify galaxies at $z\sim2$ whose Balmer/4000\,\AA\ break falls between the Euclid $Y$ and $J$ bands, producing a characteristically red $Y-J$ color. The additional requirement $J-H>0.3$ removes part of the cool-dwarf contamination (most dwarf stars lie at $J-H\lesssim0.3$), and it rejects blue galaxies: at $z\sim2$ the observed $J-H$ color probes the rest-frame optical continuum, so galaxies with $J-H<0.3$ are generally too blue to belong to the red/evolved population targeted here. We therefore expect this cut to remove few genuine massive red galaxies. The requirement $J-H>0.3$ together with the magnitude limit $J<23.0$ implies $H<22.7$, indicating that the selected galaxies are also relatively bright in the $H$ band. The sample should therefore remain highly complete for the massive population of interest, $\log(M_\star/M_\odot)\gtrsim11$, even allowing for moderate scatter in the stellar-mass estimates.

Figure~\ref{fig:selection} shows the color--color distribution of the Euclid catalog and highlights the sample selected above. After visual inspection of all 5,274 cutout images from Euclid Y, J, H bands, 218 sources (4.1\%) with satellite tracks, detector gaps, star spikes, or zero-valued pixels (masked pixels) in the central photometric 1'' aperture were flagged and removed from the sample, leaving 5,056 clean candidates.

\subsection{Complementary HSC and Spitzer/IRAC Data}

To provide the optical photometry required for photometric-redshift and stellar-population fitting, we cross-match all Euclid-selected candidates to the HSC catalog from the Hawaii eROSITA Ecliptic Pole Survey \citep[HEROES;][]{2023ApJS..266...24T}. The catalog provides photometry in the $g$, $r$, $i$, $z$, $y$, NB816, and NB921 bands, with $5\sigma$ depths of 26.5, 26.2, 25.7, 25.1, 23.9, 24.4, and 24.4 mag, respectively. We use the HSC CModel photometry, which provides approximately total fluxes and unbiased colors \citep{2018PASJ...70S...6H}. We adopt a matching radius of $1\arcsec$ and retain the nearest HSC source with {\tt is\_primary=True}.

Of the 5,056 clean Euclid-selected candidates, 4,025 (79.6\%) have HSC detections in at least one band and define the primary sample used in this work. The remaining 1,031 sources without HSC counterparts are excluded from the main analysis. To assess the nature of these unmatched objects, we retrieved HSC image cutouts from the Hyper Suprime-Cam Legacy Archive\footnote{\url{https://hscla.mtk.nao.ac.jp/doc/data-access-hscla2020/}} \citep{2021PASJ...73..735T}. We visually inspected these images and found that the unmatched sources are generally faint or undetected, indicating that the lack of a cataloged counterpart is usually not a matching failure but instead reflects intrinsically weak optical emission. These sources are therefore likely to include galaxies at higher redshift and/or heavily obscured systems. Without optical photometry, however, their photometric redshifts cannot be robustly constrained.

Optical plus near-infrared photometry alone samples only the blue-to-optical side of the rest-frame SED at $z\sim2$ and does not adequately constrain dusty stellar populations. We therefore supplement the HSC+Euclid photometry with mid-infrared measurements from \textit{Spitzer}/IRAC. 

For all 5,056 clean candidates, we perform image-based aperture photometry on the Cosmic Dawn \textit{Spitzer}/IRAC mosaics \citep{2022A&A...658A.126E, 2025A&A...695A.259E} in the four IRAC channels (3.6, 4.5, 5.8, and 8.0\,$\mu$m). We adopt a 2\arcsec-diameter aperture and estimate the local background in a 5\arcsec--7\arcsec annulus. At $z\sim2$, the target galaxies are unresolved at the IRAC resolution ($\sim2\arcsec$ FWHM), so a small aperture helps reduce contamination from neighboring sources in the crowded IRAC images. Aperture fluxes are corrected to total fluxes using point-response-function growth curves derived from the coadded point sources in the IRAC image. This procedure yields 2,561 detections in IRAC channel 1 (3.6\,$\mu$m) and 2,507 in channel 2 (4.5\,$\mu$m), with approximately 2,600 sources in the primary sample detected in at least one IRAC band.

\begin{figure}[htbp]
\centering
\includegraphics[width=\columnwidth]{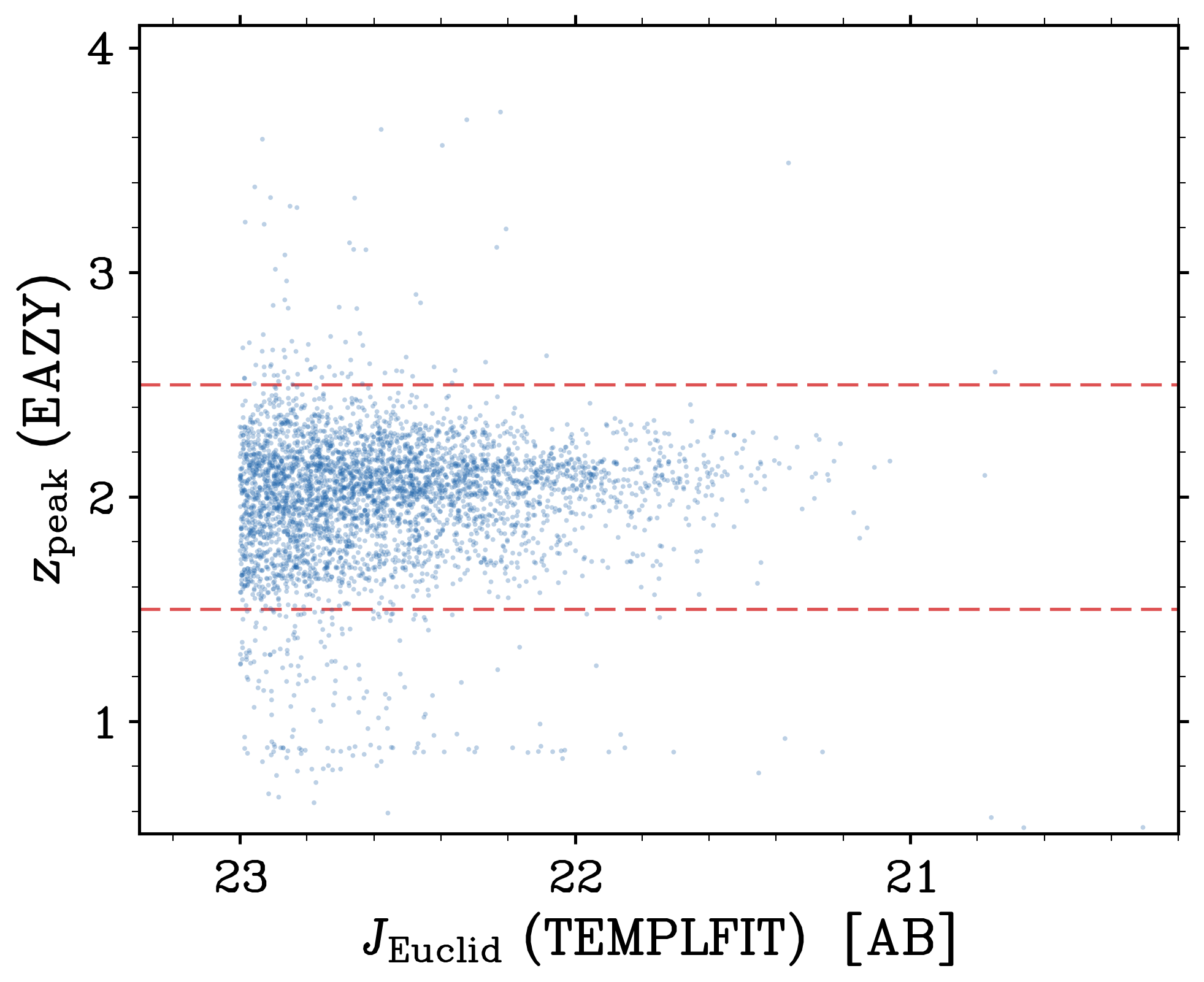}
\caption{EAZY photometric redshift $z_{\rm peak}$ versus $J$-band magnitude for the primary sample of 4,025 HSC-detected sources.
The dashed lines mark $z_{\rm peak}=1.5$ and 2.5, the redshift interval adopted for the SMF analysis.
\label{fig:z_vs_J}}
\end{figure}

\subsection{EAZY Photometric Redshifts}

Photometric redshifts for the 4,025 HSC-detected sources are estimated with EAZY \citep{Brammer08}. The input catalog contains 14-band photometry: HSC $grizy$, NB816, and NB921; Euclid NISP $YJH$; and \textit{Spitzer}/IRAC channels 1--4. 
Special treatment is required for sources fainter than the Euclid $Y$-band depth. For the 736 objects with $Y>24.5$ (18.3\% of the primary sample), we set the Euclid $Y$ flux and uncertainty to $-99$ in the EAZY input catalog, so that EAZY ignores that band entirely (\texttt{NOT\_OBS\_THRESHOLD} = $-90$). This preserves the original color selection, which for these sources is based on the lower limit $24.5-J>1.3$, while preventing the photometric-redshift fit from being driven by noisy near-limit $Y$-band measurements. For $Y$-bright sources ($Y\le24.5$), the measured Euclid $Y$ flux is retained. \rev{ For the $Y$-faint sources, the loss of the $Y$ band does not leave the photometric redshift unconstrained: the HSC optical ($griz$) photometry, together with the Euclid $J$ and $H$ bands, still brackets the Balmer/4000\,\AA\ break, so the redshift estimate remains reliable.}

We use the \texttt{eazy\_v1.6} template set with flexible non-negative template combinations (\texttt{TEMPLATE\_COMBOS=a}), adopt the \texttt{prior\_F160W\_TAO.dat} magnitude prior, and fit over a redshift grid spanning $z=0.1$--10 with $\Delta z=0.01(1+z)$. 

We adopt $z_{\rm peak}$ as the photometric redshift for each source. All 4,025 objects yield valid solutions with $z_{\rm peak}>0$. The median redshift is $z_{\rm peak}=2.04$, and 93.0\% of the sample lies within $1.5<z_{\rm peak}<2.5$, indicating that the color selection is highly effective at isolating galaxies near $z\sim2$. Figure~\ref{fig:z_vs_J} shows the distribution of $z_{\rm peak}$ as a function of $J$-band magnitude.

The NEP field is being observed by the North ecliptic pole EXtragalactic Unified Survey (NEXUS) using JWST \citep{2024arXiv240812713S, 2026arXiv260304586Z, 2026ApJS..282...54Z}, providing an opportunity for an initial spectroscopic check of our photometric-redshift estimates. At present, two sources in our sample overlap with the available NEXUS spectroscopic sample, and both show good agreement between the spectroscopic and photometric redshifts. More details are given in Section~\ref{NEXUS}.

\subsection{Stellar Mass Fitting}

We derive stellar population parameters with FAST++ \citep{Kriek09} using \citet{2003MNRAS.344.1000B} stellar population synthesis models, a \citet{2003PASP..115..763C} initial mass function, the \citet{Calzetti00} dust attenuation law with \rev{$0 \le A_V \le 3.5$}, and exponentially declining star-formation histories. For each source, the EAZY photometric redshift $z_{\rm peak}$ is held fixed during the FAST++ fit.

\begin{figure}[htbp]
\centering
\includegraphics[width=\columnwidth]{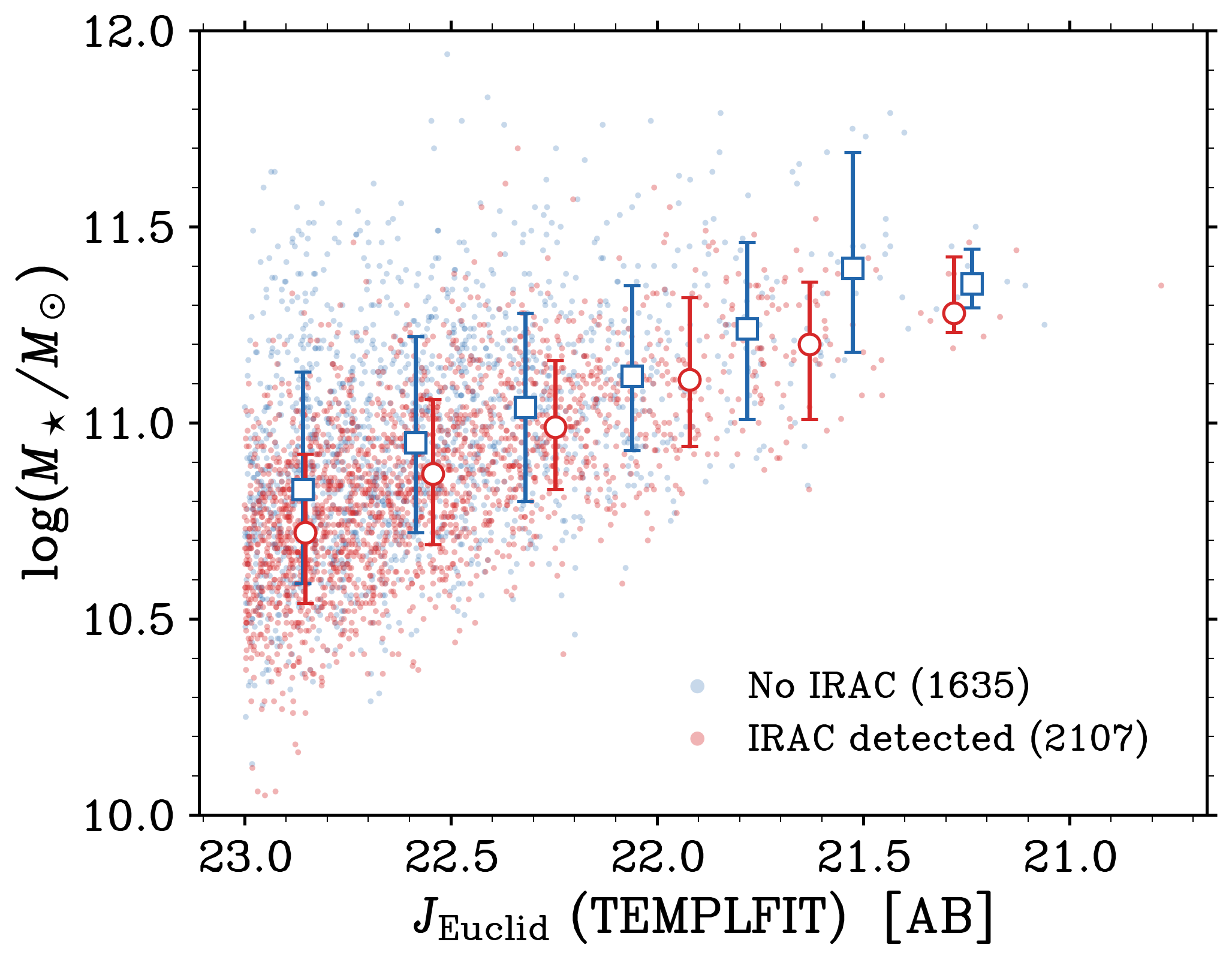}
\caption{$J$-band magnitude versus FAST++ stellar mass for sources with $z\in[1.5,2.5]$.
Red circles indicate IRAC-detected sources and blue squares indicate sources without IRAC detections.
Open symbols with error bars show the running medians for the two populations, which are nearly identical.
\label{fig:J_vs_logM}}
\end{figure}

Figure~\ref{fig:J_vs_logM} shows the relation between $J$-band magnitude and stellar mass, separating sources with and without IRAC detections. The two populations follow similar trends, with running medians differing by less than 0.2\,dex. This close agreement indicates that the absence of IRAC photometry does not introduce a significant systematic bias in the stellar-mass estimates. The distribution of the $J$ magnitude and stellar mass also shows that our $J<23.0$ selection corresponds to an approximate mass limit of $\log(M_\star/M_\odot)\gtrsim10.5$ at $z\sim2$.

\begin{figure*}
\centering
\includegraphics[width=0.95\textwidth]{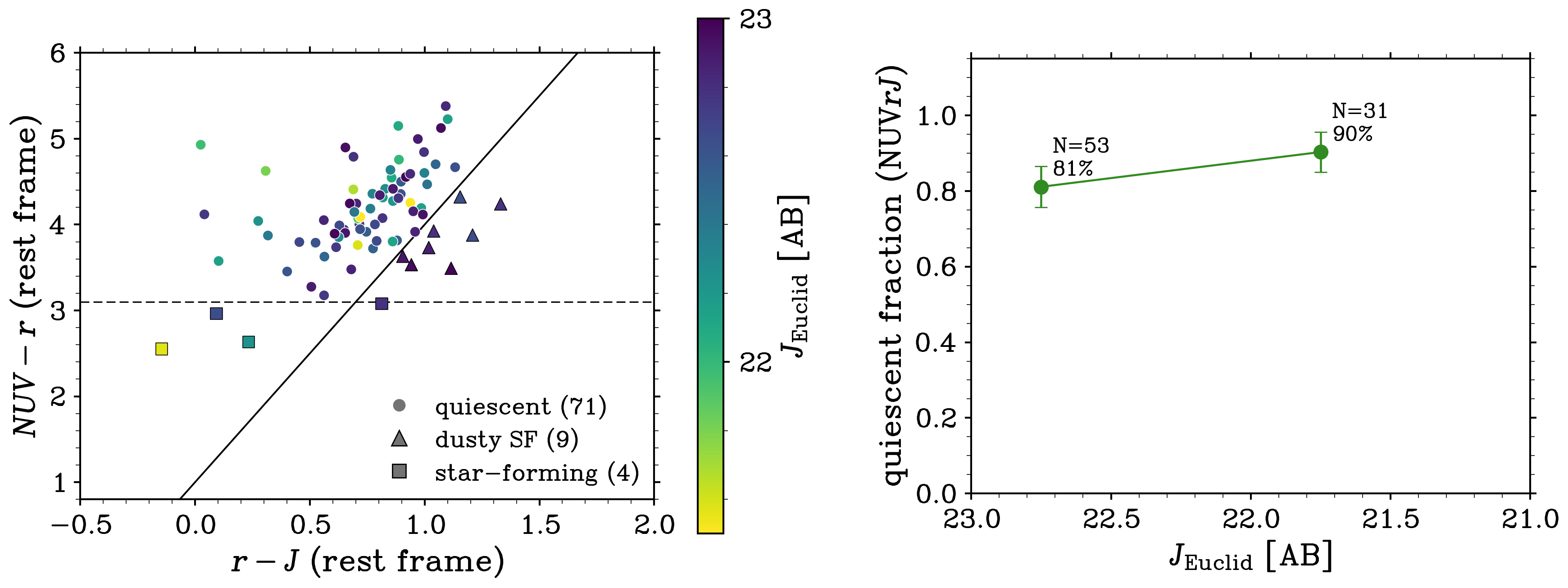}
\caption{Rest-frame $NUV-r$ versus $r-J$ diagram for the 89 Euclid DR1 COSMOS galaxies with COSMOS2020 counterparts, color-coded by their Euclid $J$-band magnitude. The grayscale background shows COSMOS2020 galaxies at $1.5<z<2.5$. The solid and dashed lines mark the quiescent/star-forming division of \citet{2013A&A...556A..55I}, and the numbers give the counts in the quiescent (71), dust-reddened star-forming (9), and blue star-forming (4) regions for the 84 galaxies with reliable rest-frame colors. The right panel shows the quiescent fraction for the brighter ($J<22.5$) and fainter ($J\ge22.5$) halves of the sample.}
\label{fig:purity}
\end{figure*}

\subsection{Selection Completeness and Purity}\label{sec:purity}

\rev{To quantify the completeness and purity of the selection directly, we apply the identical criteria to Euclid Data Release~1 (DR1) photometry of the COSMOS field, which overlaps the COSMOS2020 catalog \citep{2022ApJS..258...11W} over $\sim$2\,deg$^2$. Although the area is modest, the field has complete multi-band coverage and a well-characterised catalog, which provide the photometry and redshifts required to characterise the SEDs of the selected galaxies. The DR1 MER photometry and its validation in COSMOS are described in \citet{2026arXiv261116825G}. We use the twenty DR1 deep tiles covering the field ($\sim$1.25\,deg$^2$) and select galaxies with the same criteria as in Section~2.2, using the template-fitting (T-PHOT) fluxes, requiring $J<23.0$, $J_{\rm SNR}\ge5$, $Y-J>1.3$ (or $24.5-J>1.3$ for $Y$-faint sources), and $J-H>0.3$, and rejecting point sources, flagged detections, and deblended objects.

From 943,088 MER sources, 103 galaxies satisfy the selection. Cross-matching with COSMOS2020 within $1\arcsec$ yields 89 galaxies with SED-based redshifts, stellar masses, and rest-frame colors, which we use for the validation; the remaining 14 fall in regions masked in the images used for the COSMOS2020 source selection (for example around bright stars). Figure~\ref{fig:purity} classifies these galaxies in the rest-frame $NUV-r$ versus $r-J$ plane using the quiescent/star-forming division of \citet{2013A&A...556A..55I}. Among the 84 counterparts with reliable rest-frame colors, 71 (85\%) lie in the quiescent region, 9 (11\%) in the dust-reddened star-forming region, and 4 (5\%) in the blue star-forming region. The quiescent fraction is higher for the brighter half of the sample, $90\pm5$\% (28/31) at $J<22.5$, than for the fainter half, $81\pm5$\% (43/53) at $J\ge22.5$, indicating that residual star-forming contamination is confined to the fainter, lower-mass end. The eight selected galaxies with spectroscopic redshifts all lie at $1.5<z_{\rm spec}<2.5$ (median $z_{\rm spec}=2.2$), consistent with the color selection isolating galaxies at cosmic noon. The deeper DR1 photometry also provides a check on the $Y$-faint branch of the NEP selection (Section~2.4): no galaxy with $J<23$ has $Y>24.5$ in COSMOS (0 of 103), indicating that the branch is specific to the shallower $Y$ depth of the Q1 NEP field and is sensitive to photometric noise near the limit.

}

\section{Stellar Mass Function at $z\sim2$}\label{sec:smf}

\begin{figure*}[htbp]
\centering
\includegraphics[width=2\columnwidth]{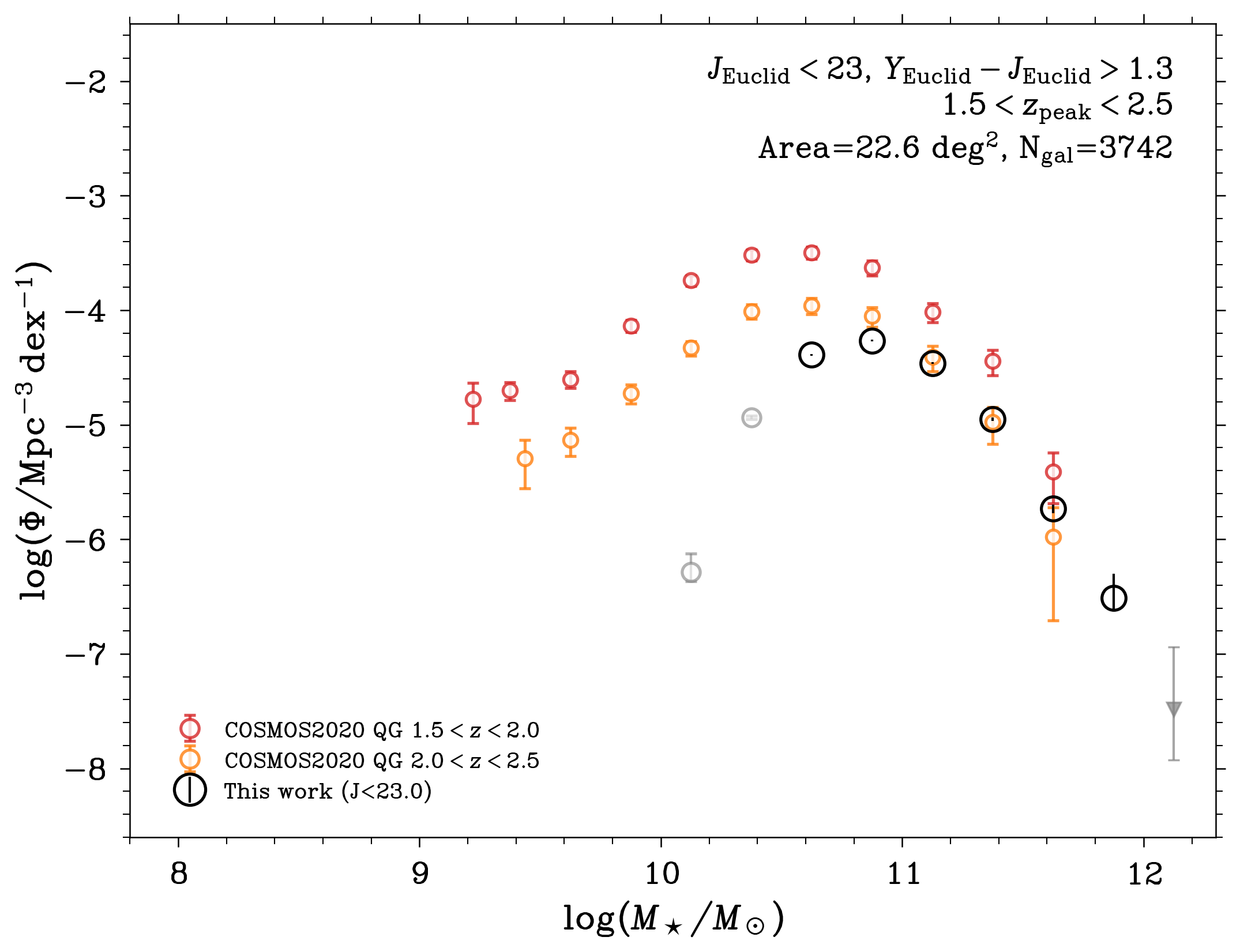}
\caption{Stellar mass function of Euclid-selected red galaxies at $1.50<z<2.50$.
Black open circles denote bins with $N_{\rm gal}\ge5$ that are complete; gray open smaller circles mark incomplete bins at $\log M_\star/M_\odot<10.5$ where the $J<23$ flux limit becomes important; the gray downward triangle at the highest mass has $N_{\rm gal}<5$ and is not statistically meaningful. For comparison, the COSMOS2020 quiescent-galaxy SMFs from \citet{2023A&A...677A.184W} are shown in red ($1.5<z<2.0$) and orange ($2.0<z<2.5$). Systematic uncertainties from stellar mass estimates are discussed in Section~\ref{uncertainty}. 
\label{fig:smf}}
\end{figure*}

\subsection{$1/V_{\rm max}$ Method with Selection-Aware Volumes}

We estimate the stellar mass function (SMF) using the classical $1/V_{\rm max}$ estimator \citep{Schmidt68}, with the additional requirement that the accessible volume for each galaxy must reflect our color and magnitude selection. Rather than adopting a single survey volume for all objects, we compute an individual $V_{\rm max}$ for each source using its best-fit SED.

For each galaxy, we take the FAST++ best-fit template and shift it over a grid of trial redshifts, $z_{\rm try}=0.5$--5.0 in steps of $\Delta z=0.05$. At each trial redshift, we compute synthetic Euclid NISP $Y$, $J$, and $H$ photometry from the redshifted template and determine whether the source would satisfy our selection criteria, namely $Y-J>1.3$ (or the lower-limit condition $24.5-J>1.3$ for $Y$-faint sources), $J-H>0.3$, and $J<23.0$. This procedure defines the redshift interval $\Delta z_{\rm sel}$ over which each galaxy would remain in the sample.

The maximum accessible comoving volume is then obtained by integrating over this redshift interval and multiplying by the survey solid angle. Crucially, we clip the integration limits to the SMF redshift range: $z_{\rm min}={\rm max}(z_{\rm min,raw},\,1.5)$ and $z_{\rm max}={\rm min}(z_{\rm max,raw},\,2.5)$, so that only the volume within $z=[1.5,2.5]$ is counted. In this way, the inferred $V_{\rm max}$ depends explicitly on both the galaxy SED and the SMF analysis window. A galaxy whose best-fit template satisfies the color cuts only over a narrow redshift range receives a smaller $V_{\rm max}$, and therefore a larger statistical weight, than a galaxy that would remain in the selection box over a broader interval.

\rev{For the 736 $Y$-faint sources (Section~2.4), this lower-limit branch yields a median selection interval of $\Delta z_{\rm sel}=0.35$, compared with 0.75 for $Y$-bright sources, and a median $V_{\rm max}$ of $0.9\times10^8$\,Mpc$^3$, a factor of two smaller than for $Y$-bright galaxies ($2.0\times10^8$\,Mpc$^3$). These galaxies lie about 0.3\,mag fainter in $J$ (median 22.85 versus 22.55) and about 0.17\,dex lower in stellar mass (10.75 versus 10.92), and they account for only 37 of the 506 galaxies above $\log(M_\star/M_\odot)=11.2$ (7\%). The $1/V_{\rm max}$ estimator therefore assigns them larger weights: the branch contributes galaxies predominantly near the flux limit and at the lower-mass end, while the massive end is dominated by $Y$-bright objects.}

For approximately 20\% of the sources with $z_{\rm peak}\in[1.5,2.5]$, the best-fit template does not reproduce the $Y-J>1.3$ selection color at any trial redshift within $z=[1.5,2.5]$, despite the source having been selected by its measured TEMPLFIT photometry. The 14-band SED fitting balances constraints across the full wavelength range from HSC optical to IRAC mid-infrared, and the resulting best-fit template can have a synthetic $Y-J$ color that is systematically bluer than the directly measured value. In such cases the template-shifting method cannot assign a meaningful selection-aware $V_{\rm max}$; we therefore adopt the full comoving volume of the $z=[1.5,2.5]$ bin, $V_{\rm full}=2.63\times10^8$\,Mpc$^3$, as a conservative fallback.

Our final sample for the SMF comprises 3,742 galaxies with $z_{\rm peak}\in[1.5,2.5]$ and a median $V_{\rm max}$ of $1.82\times10^8$\,Mpc$^3$, close to the area-scaled comoving volume of $2.63\times10^8$\,Mpc$^3$ over the full redshift bin.

The SMF error bars shown in Figure~\ref{fig:smf} represent Poisson uncertainties propagated from $N_{\rm gal}$ in each bin, computed using the approximation for small-number statistics from \citet{1986ApJ...303..336G}.\footnote{The \citet{1986ApJ...303..336G} approximation provides asymmetric confidence limits for Poisson-distributed counts, valid for $N\ge0$. For $N\ge50$, it reduces to the standard $\sqrt{N}$ Gaussian approximation.} Stellar mass uncertainties are not explicitly propagated into the error bars in Figure \ref{fig:smf}, and will be discussed in Section \ref{uncertainty}.

\subsection{SMF Results}

Applying the redshift selection $1.5<z_{\rm peak}<2.5$, we construct the SMF in 0.25\,dex stellar-mass bins using the selection-aware $1/V_{\rm max}$ weights. Table~\ref{tab:smf} lists the resulting number densities, and Figure~\ref{fig:smf} compares our SMF with the quiescent-galaxy SMF from COSMOS2020 \citep{2023A&A...677A.184W}.

Within the measured mass range, the SMF reaches its maximum at $\log(M_\star/M_\odot)\approx10.88$, where we find $\log\Phi=-4.20$. At $\log(M_\star/M_\odot)\gtrsim10.8$, our measurements are in good agreement with the COSMOS2020 quiescent-galaxy SMF of \citet{2023A&A...677A.184W}, suggesting that our simple Euclid color selection captures the bulk of the massive red population identified in deeper multi-wavelength surveys. At the highest masses, the robust SMF extends to $\log(M_\star/M_\odot)\sim11.9$. A final bin at $\log(M_\star/M_\odot)\sim12.1$ contains only two objects and is therefore not statistically meaningful. This is consistent with the extreme rarity of such systems at these redshifts. Although the number statistics in the uppermost bins remain limited, the wide Euclid survey area reduces the statistical uncertainties relative to previous deep-field measurements and provides an improved census of the rarest massive galaxies.

At lower stellar masses, the SMF becomes increasingly incomplete because of the $J<23.0$ flux limit, which corresponds to an approximate stellar-mass threshold of $\log(M_\star/M_\odot)\sim10.5$ at $z\sim2$. We therefore regard the bins below $\log(M_\star/M_\odot)\approx10.5$ as incomplete. \rev{In addition, the COSMOS-based test in Section~\ref{sec:purity} shows that the color selection is quiescent-dominated at the massive end but includes a growing fraction of star-forming galaxies toward lower masses, so the $10.5<\log(M_\star/M_\odot)<11$ bins should also be interpreted with this purity caveat.}

\begin{table}[htbp]
\centering
\caption{Stellar Mass Function of Euclid-selected Red Galaxies ($1.5<z_{\rm peak}<2.5$, $J<23.0$). The flag ``low $N_{\rm gal}$'' marks the highest-mass bin, which contains $N_{\rm gal}<5$ galaxies.\label{tab:smf}}
\begin{tabular}{cccc}
\hline
$\langle\log(M_\star/M_\odot)\rangle$ & $N_{\rm gal}$ & $\log\Phi$ [Mpc$^{-3}$\,dex$^{-1}$] & Flag \\
\hline
10.12 &    7 & $-6.29^{+0.16}_{-0.08}$ & incomplete \\
10.38 &  163 & $-4.94^{+0.02}_{-0.02}$ & incomplete \\
10.62 &  861 & $-4.39\pm0.01$ & complete \\
10.88 & 1394 & $-4.26\pm0.01$ & complete \\
11.12 &  918 & $-4.46\pm0.01$ & complete \\
11.38 &  333 & $-4.95\pm0.02$ & complete \\
11.62 &   54 & $-5.73\pm0.04$ & complete \\
11.88 &   10 & $-6.51^{+0.21}_{-0.12}$ & complete \\
12.12 &    2 & $-7.48^{+0.55}_{-0.44}$ & low $N_{\rm gal}$ \\
\hline
\end{tabular}
\end{table}

\section{Discussion}

\subsection{IRAC Constraints and Dust-related Systematics}

A major concern for any color-selected red-galaxy sample is contamination by dusty star-forming galaxies, which can reproduce the red $Y-J$ and $J-H$ colors typical of evolved systems. 
Although the present work does not attempt a full separation of quiescent and dusty populations, the available IRAC data provide a crucial empirical test to assess whether the absence of mid-infrared detections introduces a significant bias in the derived stellar masses.

\begin{figure}[htbp]
\centering
\includegraphics[width=\columnwidth]{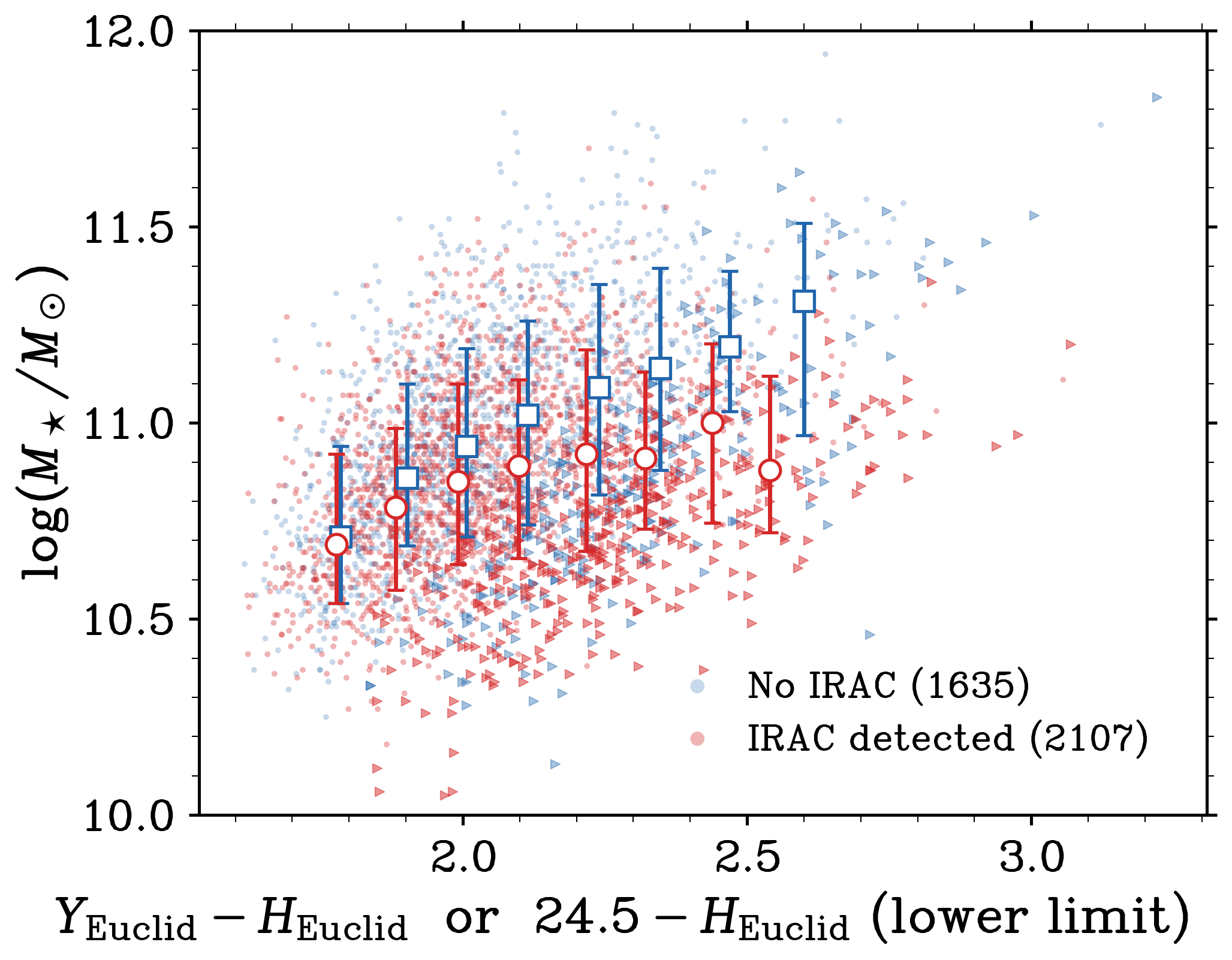}
\caption{Stellar mass versus $Y-H$ color for sources with $z\in[1.5,2.5]$, including both $Y$-bright and $Y$-faint regimes.
Blue squares indicate sources without IRAC detections, and red circles indicate IRAC-detected sources.
Open symbols with error bars show the running medians of the two subsamples, which are nearly identical.
\label{fig:ir_test}}
\end{figure}

Figure~\ref{fig:ir_test} compares the stellar mass and $Y-H$ color for sources with and without IRAC detections. The two subsamples occupy roughly the same locus in this parameter space. While their median trends indicate that the IRAC-detected targets have systematically lower stellar masses by approximately 0.3 dex for the reddest galaxy population, this mild offset does not dramatically alter the overall mass distribution at the population level.

\rev{Submillimeter surveys of dusty star-forming galaxies provide a useful benchmark. The SMG stellar mass function of \citet{2020MNRAS.494.3828D} is comparable to or exceeds the massive quiescent SMF at $\log(M_\star/M_\odot)\gtrsim11.2$. Massive dusty star-forming galaxies are therefore not negligible in a purely number-density sense, and we cannot exclude a priori that a large fraction of our $J$-band-bright red sample consists of dusty galaxies. We therefore rely on the empirical constraints: the COSMOS-based purity test of Section~\ref{sec:purity} and the estimate of the dusty galaxy fraction in the next section.}


\subsection{Dusty-Galaxy Contamination from Mid- or Far-Infrared Data}

Although our IRAC comparison (Figure \ref{fig:ir_test}) suggests that missing mid-infrared coverage does not introduce a strong systematic bias in the stellar-mass estimates, direct far-infrared constraints are needed to quantify the actual level of dusty-galaxy contamination in the sample. We therefore matched the 4,025 HSC-detected sources with two complementary far-infrared datasets covering portions of the NEP field: (1) archival {\it Spitzer}/MIPS imaging at 24\,$\mu$m, tracing warm dust heated by ongoing star formation or AGN activity; and (2) the {\it Herschel}/SPIRE matched-filter (MF) blind catalog from the Herschel Extragalactic Legacy Project (HELP) project \citep{2019MNRAS.490..634S, 2021MNRAS.507..129S}, providing three-band (250, 350, and 500\,$\mu$m) forced photometry for 9,848 sources detected in the AKARI-NEP field.

Neither dataset provides full coverage of the Euclid field; all fractions below are reported relative to the number of sources with valid science pixels in the relevant dataset. For MIPS, we performed aperture photometry with a $6\arcsec$ diameter circular aperture on the 34 mosaic tiles covering the NEP field. 
Among the 4,025 Euclid-selected sources, 368 have MIPS coverage, and 11 sources\footnote{One additional source (ObjID 2724179175664284695) with ${\rm S/N_e}=86.8$ was flagged as aperture-contaminated by a nearby bright IR source and excluded.} (3.0\%) have S/N$ > 5$.
For SPIRE data, we cross-matched the Euclid sample with the SPIRE MF blind catalog using a matching radius of $9\arcsec$ (half the 250\,$\mu$m beam FWHM). 
Of the 1,714 sources with valid SPIRE coverage, 85 (5.0\%) have an MF-catalog counterpart, of which 43 (2.5\%) have ${\rm S/N} > 5$ in at least one band. The two datasets jointly cover 325 sources. Only one of these (ObjID 2692143693665551183) is detected at ${\rm S/N}>5$ in both MIPS and SPIRE. 

Both detection rates should be regarded as upper limits: MIPS covers only 9\% of the full sample, and the SPIRE MF catalog is confusion-limited \citep[$\sim6$\,mJy at $1\sigma$ across the 250--500\,$\mu$m bands;][]{2010A&A...518L...5N}, with possible chance associations given its $\sim4\arcsec$ positional uncertainty. 

These low detection fractions (3.0\% at 24\,$\mu$m and 2.5\% at 250--500\,$\mu$m) suggest that hyper-luminous dusty star-forming galaxies and heavily obscured AGNs are unlikely to constitute a major contaminating population in our $Y-J$-selected sample. 

However, these data alone do not rule out the presence of fainter dusty systems below the Herschel confusion limit. As an order-of-magnitude estimate, a $250\,\mu$m flux of $\sim6$\,mJy (corresponding to the $1\sigma$ confusion noise) at $z\sim2$ translates to $L_{\rm IR}\sim1.5-2\times10^{12}\,L_\odot$ for a representative infrared SED, implying a star formation rate of $\mathrm{SFR}\sim150$--$200\,M_\odot\,\mathrm{yr}^{-1}$ for a \citet{2003PASP..115..763C} IMF. If such sources lie near the star-forming main sequence at this epoch, they would typically possess stellar masses of $\log(M_\star/M_\odot)\sim10.8$--$11.0$. This explicitly suggests that dusty contamination, if present, is likely to affect the sample near the transition to the high-mass regime rather than in the extreme high-mass tail ($\log(M_\star/M_\odot) > 11.0$). 

\subsection{Excluded Populations: HSC-dark Sources}

One excluded population consists of the 1,031 clean Euclid-selected sources without HSC counterparts within $1\arcsec$. Their lack of detectable optical emission makes them difficult to characterize with the currently available data. A plausible interpretation is that many of these systems lie at higher redshift ($z\gtrsim3$), where either the Balmer/4000\,\AA\ break, the 2640\,\AA\ break, or the Lyman break has shifted into or beyond the Euclid $Y$ band. Others may instead be heavily obscured galaxies with intrinsically faint rest-frame UV emission.

Because reliable photometric redshifts cannot be obtained without optical constraints (otherwise some sources are assigned spurious $z\gtrsim9$ solutions by EAZY through a Lyman-break degeneracy), these sources are omitted from the present SMF analysis. Nevertheless, they remain promising targets for future study, particularly as potential candidates for massive galaxies at redshifts beyond the main $z\sim2$ selection window.

\begin{figure}[htbp]
\centering
\includegraphics[width=1\columnwidth]{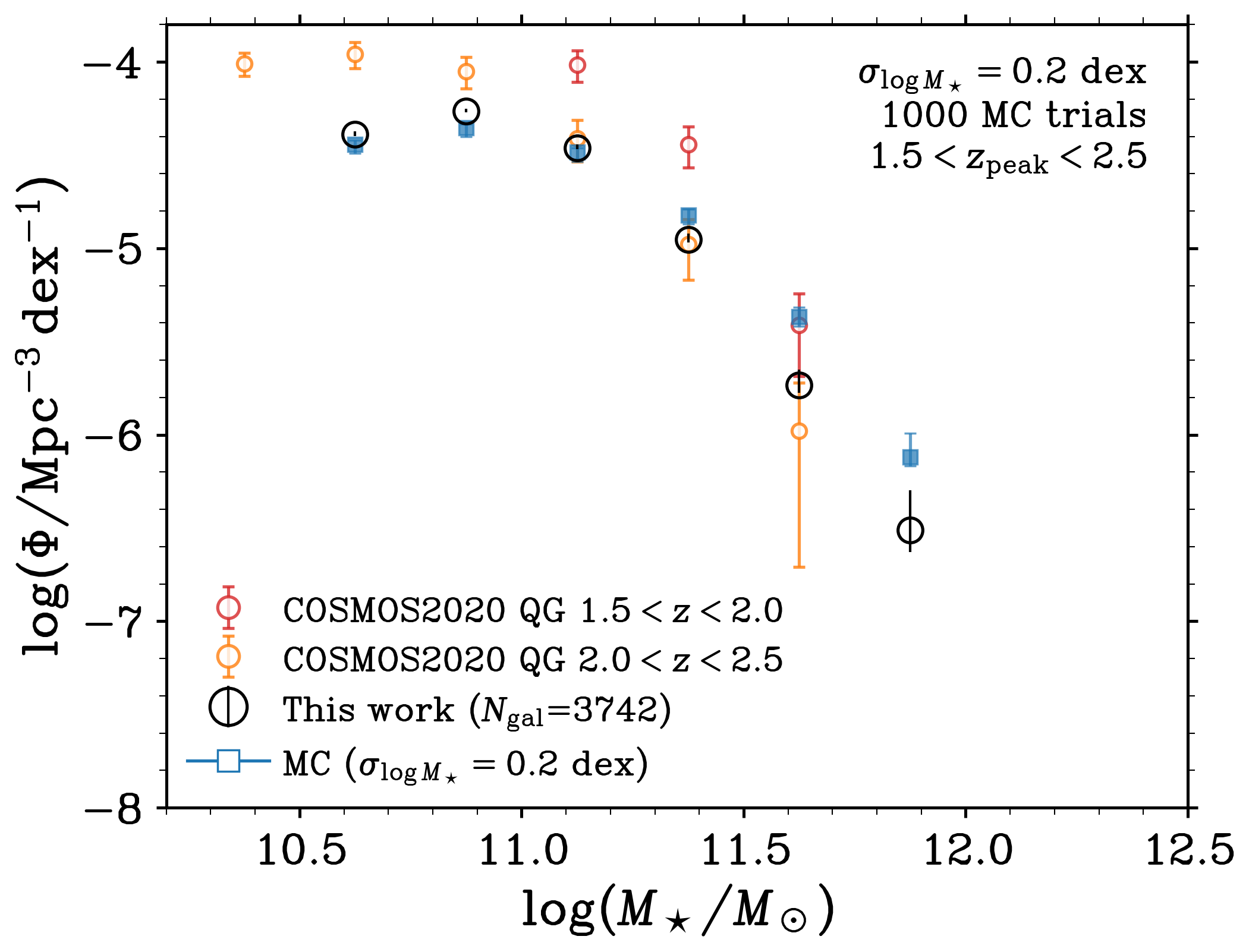}
\caption{
Impact of stellar-mass uncertainties on the SMF. Black open circles with error bars show the fiducial SMF with Poisson uncertainties. Blue squares show the median SMF from 1,000 Monte Carlo trials in which each galaxy's $\log M_\star$ was perturbed by a Gaussian scatter of $\sigma_{\log M_\star}=0.2\,\mathrm{dex}$; the error bars indicate the 16th--84th percentile spread among the trials. The COSMOS2020 quiescent-galaxy SMFs from \citet{2023A&A...677A.184W} are shown for comparison (red: $1.5<z<2.0$; orange: $2.0<z<2.5$). The imposed mass scatter produces only modest changes at intermediate masses but increases the inferred number density at the steep high-mass end, illustrating the importance of Eddington bias for the rarest systems.
\label{fig:massscatter}}
\end{figure}

\begin{figure*}
\centering
\includegraphics[width=2\columnwidth]{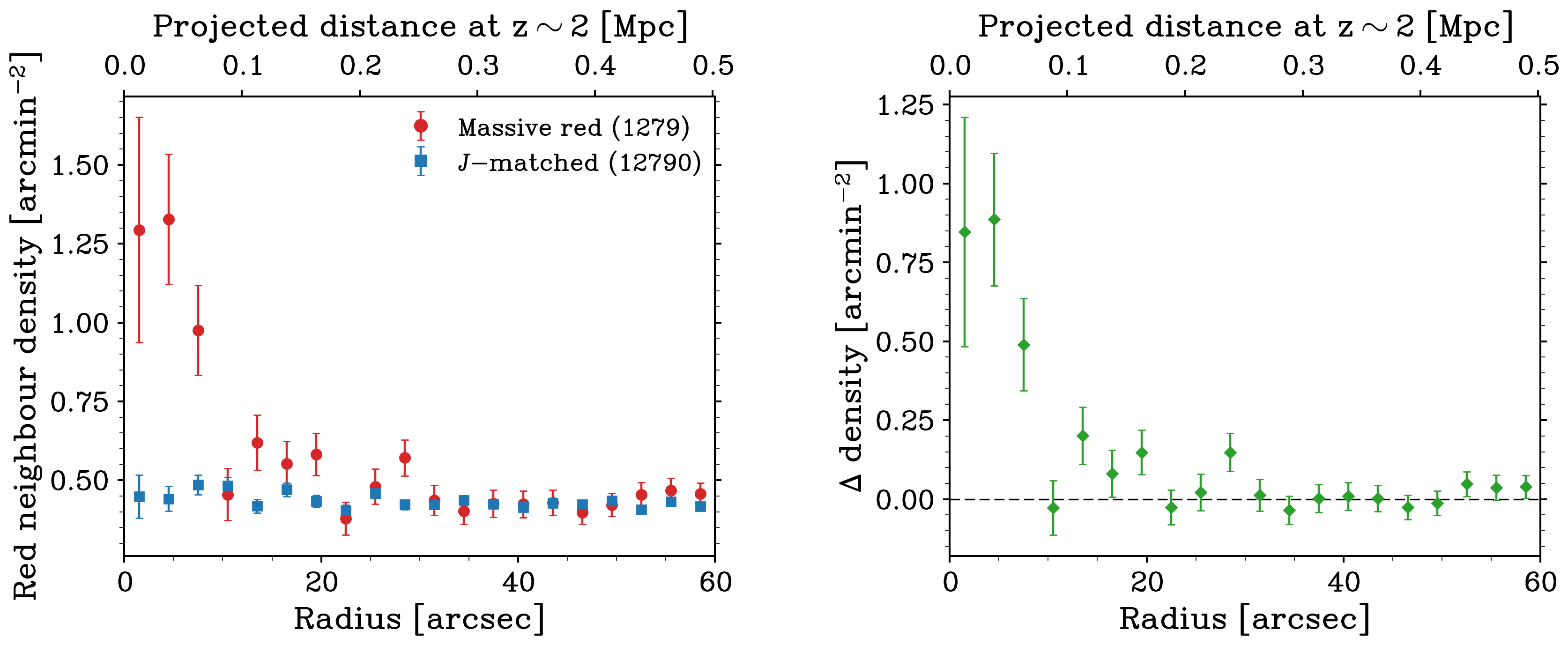}
\caption{
Radial surface-density profile of red ($Y-J>1.3$) neighbors around massive red galaxies ($\log M_\star/M_\odot > 11.0$, $z_{\rm peak}\in[1.5,2.5]$) and a $J$-band-magnitude-matched control sample.
\emph{Left:} Mean surface density of red neighbors as a function of projected radius. Red circles show the profile around the massive red galaxies ($N=1279$), and blue squares show the corresponding profile for the $J$-matched control sample ($N=12{,}790$). Error bars denote the standard error of the mean.
\emph{Right:} Excess density $\Delta \equiv \Sigma_{\rm sci} - \Sigma_{\rm ctrl}$ (green diamonds). The gray horizontal dashed line marks $\Delta=0$. An excess of red neighbors is apparent within $\sim9\arcsec$ ($\sim75$\, kpc), with density ratios of $2$--$3\times$ relative to the control sample. Beyond this scale, the excess is consistent with zero within the measurement uncertainties.
The upper horizontal axis indicates the corresponding projected scale at $z\sim2$.
\label{fig:clustering}}
\end{figure*}

\subsection{Systematic Uncertainty in Stellar Mass Estimates}\label{uncertainty}

A key residual uncertainty in this work is the extent to which the available photometry constrains the stellar mass-to-light ratios of the reddest galaxies. In particular, broadband photometry sampling only the rest-frame UV to optical SED can have difficulty distinguishing genuinely old stellar populations from heavily reddened systems with ongoing star formation. The IRAC bands provide critical leverage on this degeneracy at $z\sim2$ by extending the SED coverage into the rest-frame optical.

Our comparison of sources with and without IRAC detections suggests that the absence of IRAC coverage does not introduce a strong systematic bias at the population level. However, for the reddest objects, the inclusion of IRAC photometry can reduce the inferred stellar masses by up to $\sim0.3$--0.5\,dex, indicating that masses derived without mid-infrared constraints may be overestimated in the most degenerate cases. This effect is expected to be most important near the transition to the high-mass regime, where dusty and evolved populations are more difficult to separate.

The formal FAST++ fitting errors (median $\sim0.08$\,dex) reflect only the photometric uncertainties and likely underestimate the true uncertainty in the stellar masses. Additional scatter arises from SED-model choices, including the adopted templates, star-formation histories, and dust prescriptions. Motivated by comparisons in the literature, we adopt a representative systematic mass scatter of $\sigma_{\log M}=0.2$\,dex and evaluate its impact on the SMF through a Monte Carlo experiment. We perform 1,000 realizations in which each galaxy's $\log M_\star$ is perturbed by a Gaussian random offset with $\sigma_{\log M_\star}=0.2$\,dex, and the SMF is recomputed in each trial. As shown in Figure~\ref{fig:massscatter}, the effect is modest at intermediate masses ($\log M_\star/M_\odot\sim10.6$--11.1), where the SMF is relatively flat: the median change in $\Phi$ is typically $\lesssim20\%$, and the overall shape of the SMF is preserved. By contrast, at the steep high-mass end ($\log M_\star/M_\odot\gtrsim11.4$), Eddington bias becomes important, increasing $\Phi$ by a factor of $\sim1.4$--2.5 in the Monte Carlo trials. For a more conservative scatter of $\sigma_{\log M_\star}=0.3$\,dex, the corresponding enhancement would be of order $\sim2$--4.

We therefore retain the Poisson-only uncertainties as the fiducial error bars in Figure~\ref{fig:smf}, but caution that the highest-mass bins may be systematically biased high by up to a factor of order 2 because of stellar-mass scatter. 

\subsection{AGN Contamination}\label{agn}

\rev{To assess how AGN contamination affects the stellar-mass estimates and the SMF, we test for AGN signatures with the two diagnostics available in this field. In the 0.34\,deg$^2$ Chandra NEP sub-field \citep{2015MNRAS.446..911K}, three of the 62 galaxies in the SMF window (4.8$\pm$2.7\%) lie within $2\arcsec$ of an X-ray source. Their implied 0.5--7\,keV luminosities, $L_{\rm X}=(0.6-2.2)\times10^{44}$\,erg\,s$^{-1}$, identify them as luminous AGN rather than stellar or normal-galaxy X-ray emitters. Two of the three are listed in the optical identification catalogue of \citet{2024A&A...689A..83M} without a secure classification or redshift, consistent with optically faint, obscured AGN, and none is classified as a star or a normal galaxy. This sub-field contains only one galaxy above $\log(M_\star/M_\odot)=11.4$, so it provides a reference AGN fraction rather than a constraint on the most massive objects.

We also attempted to identify AGN with the IRAC $3.6-4.5\,\mu$m color, which traces hot dust in the AGN torus. Requiring S/N$\,>3$ in both channels and a color significance above $3\sigma$, 187 of 1,941 galaxies in the SMF window (9.6\%) satisfy $[3.6]-[4.5]>0.8$\,mag (Vega; $\approx$0.33\,mag in AB), the single-color form of the mid-infrared wedge of \citet{2005ApJ...631..163S}; the incidence is essentially independent of mass (45/507, 9\%, at $\log(M_\star/M_\odot)>11$; 2/21, 10\%, above 11.4). However, \citet{2005ApJ...631..163S} caution that at $z\approx2$ the redshifted 1.6\,$\mu$m stellar bump enters the 4.5\,$\mu$m band and can also redden quiescent galaxies without an AGN, which remain blue in $[5.8]-[8.0]$; the full four-band wedge would remove this population but requires S/N$\,>3$ at 5.8 and 8.0\,$\mu$m, which only 27 of the 3,742 galaxies reach. We therefore regard the 9.6\% as an upper limit on AGN-like mid-infrared SEDs rather than as a measurement of the AGN fraction. The two diagnostics are complementary rather than redundant: only one of the three X-ray AGN is IRAC-red, and only one of the four IRAC-red galaxies in the X-ray sub-field is an X-ray source. For comparison, none of the 1,152 galaxies within the footprint of the machine-learning AGN catalogue of \citet{2021A&A...651A.108P} (465 candidates) is listed in that catalogue, although we caution that its parent sample is not identical to ours.

Combining the X-ray matches and the IRAC AGN-like objects gives a conservative AGN-candidate pool of 189 of the 3,742 galaxies in the SMF window (5.1\%). Removing this pool changes the number densities by at most 0.03\,dex in any mass bin ($-0.028$, $-0.013$, $-0.009$ and 0.000\,dex in the four bins above $\log M_\star=10.5$). AGN candidates therefore do not drive the shape or normalization of the massive end.

We further examined individually the two galaxies in the highest-mass bin, at $\log M_\star=12.05$ and 12.11, with best-fit $A_V=2.70$ and 2.90 and reduced $\chi^2=4.7$ and 5.8. Neither is detected in the IRAC bands, so their SEDs are constrained by rest-frame UV/optical photometry alone and their stellar masses may be biased high. Refitting both objects with FAST++ and the same templates but with the attenuation capped at $A_V\le1.5$ lowers their masses to $\log M_\star=11.66$ and 11.56 ($\Delta\log M_\star=-0.39$ and $-0.55$), while the reduced $\chi^2$ increases to 6.7 and 9.9. The highest-mass bin (the bin shown as a downward triangle in Figure~\ref{fig:smf}) is therefore limited by the degeneracy between dust attenuation and an old red stellar population rather than by AGN contamination. More generally, a bin containing only two objects is intrinsically dominated by Poisson fluctuations and by object-by-object systematics; we therefore regard the SMF at $\log(M_\star/M_\odot)\gtrsim12$ as indicative only, and note that tighter constraints at the extreme massive end will require the larger area of Euclid DR1.}

\subsection{Clustering Signatures: Excess of Red Neighbors on $\sim$100\,kpc Scales}

The SMF analysis in Section~\ref{sec:smf} shows that the color-selected massive red galaxies at $z\sim2$ are abundant and can be characterized statistically in terms of their number density. A natural next question is whether these galaxies also occupy locally overdense environments, as expected if they are related to the progenitors of present-day massive early-type galaxies, which preferentially reside in groups and clusters. Rather than attempting a formal clustering measurement, such as a full analysis of the angular correlation function $w(\theta)$, we carry out a simple empirical test of whether the Euclid-selected massive red galaxies show an excess of similarly red neighbors on halo-like scales relative to other galaxies of comparable observed luminosity.

We therefore construct a $J$-band-magnitude-matched control sample and compare the radial number-density profile of red ($Y-J>1.3$) neighbors around the massive red galaxies with that around equally bright control galaxies. We intentionally do not impose a photometric-redshift constraint on the control sample, since the purpose of this test is to assess whether the simple observed-frame color selection already isolates a population with a distinct environmental signature.

We select the 1,279 galaxies with $\log(M_\star/M_\odot)>11.0$ in our primary sample as center galaxies. For each center, we identify 10 control galaxies from the full Euclid Q1 NEP catalog ($J<24.5$, SNR $J>5$, Decl.${}>64^{\circ}$) whose $J$-band magnitude lies within $\pm0.4$\,mag of that of the center. The resulting control sample closely matches the $J$-band magnitude distribution of the science sample (median $|\Delta J|=0.025$\,mag), but has no imposed color criterion. We then count red neighbors, defined by the same $Y-J>1.3$ criterion and drawn from the full tracer pool, in concentric annuli of width 3\arcsec\ from 0\arcsec\ to 60\arcsec\ (roughly 0.5\, Mpc at $z=2$) around each center galaxy, excluding the center itself. For each annulus, we compute the mean surface density of red neighbors, and show the resulting radial profiles in Figure~\ref{fig:clustering}.

The most prominent feature is an excess of red neighbors around the massive red galaxies on scales of $\lesssim9\arcsec$ ($\lesssim75$\, kpc). Beyond $9\arcsec$, the density ratio approaches unity and the excess $\Delta$ becomes consistent with zero within the measurement uncertainties. These scales are broadly comparable to the virial radii expected for dark-matter halos hosting galaxies with $\log(M_\star/M_\odot)\gtrsim11$ at $z\sim2$, for which $R_{\rm vir}\sim100$--200\, kpc for halo masses of $M_h\sim10^{12}$--$10^{13}\,M_\odot$ \citep[e.g., ][]{2013ApJ...770...57B}. The observed excess therefore suggests that the Euclid-selected massive red galaxies preferentially inhabit locally overdense red environments on halo-like scales. In this sense, the signal is consistent with an emerging population of red companions,  including quenched satellite galaxies in the same dark-matter halos, and suggests that environmental quenching and halo assembly are already underway by $z\sim2$.

\section{Summary}

Our analysis shows that a simple Euclid NISP color selection can efficiently identify massive red galaxies at $z\sim2$ over cosmologically significant volumes. The resulting stellar mass function agrees well with the massive end of the quiescent-galaxy SMF, with substantially reduced statistical uncertainties relative to previous deep-field measurements, indicating that this straightforward selection captures the bulk of the same population recovered by deeper and more complex multi-wavelength methods. The principal strength of the Euclid approach lies in survey area: even the Q1 NEP data already provide improved statistics for the rarest massive galaxies, where previous studies have been limited by small-number statistics and cosmic variance. 

At the same time, our analysis also shows that although these systems can be efficiently selected with simple near-infrared colors, precise measurements of their redshifts, stellar masses, and dust content still require broader multi-wavelength coverage, particularly in the optical and mid-infrared. Wide-area selection and accurate physical characterization therefore remain complementary goals.

More broadly, these results demonstrate that a very simple wide-area near-infrared color selection can already provide a powerful route to the massive red-galaxy population at cosmic noon. A radial neighbor-count analysis shows that the most massive systems ($\log M_\star/M_\odot>11$) exhibit an excess of similarly red neighbors on halo-like scales ($\lesssim 75$ kpc), indicating that these galaxies already reside in overdense environments by $z\sim2$. Future Euclid releases, covering vastly larger areas, will transform constraints on the high-mass end of the stellar mass function. In combination with forthcoming \textit{Roman} and LSST imaging, X-ray surveys with \textit{SRG}/eROSITA \citep{2024A&A...685A.106B}, and complementary multi-wavelength data, such samples will enable a much more complete census of the abundance, structure, environments, and evolutionary pathways of the most massive galaxies at $z\sim2$ and beyond.

\begin{acknowledgments}

\rev{We thank the referee for a careful reading of the manuscript and for comments that improved its clarity and rigor. We also thank Dr. Ian Smail for insightful comments.}

This work is sponsored by the Chinese Academy of Sciences (CAS), through grant Y329011V01 to the CAS South America Center for Astronomy (CASSACA). C.C. is supported by the CASSACA Key Research Project E52H540101 / E52H540201 / E52H540301 and the NAOC Research Program E5TG540101.

We thank the Euclid consortium for making the Q1 data publicly available.

This research has made use of the NASA/IPAC Infrared Science Archive, which is funded by the National Aeronautics and Space Administration and operated by the California Institute of Technology. The specific dataset used in this study is available via the Digital Object Identifier 10.26131/IRSA566.

This research has benefited from the SpeX Prism Spectral Libraries, maintained
by Adam Burgasser at \url{https://cass.ucsd.edu/~ajb/browndwarfs/spexprism/index.html}.

This paper is based [in part] on data from the Hyper Suprime-Cam Legacy Archive (HSCLA), which is operated by the Subaru Telescope. The original data in HSCLA was collected at the Subaru Telescope and retrieved from the HSC data archive system, which is operated by the Subaru Telescope and Astronomy Data Center at National Astronomical Observatory of Japan. The Subaru Telescope is honored and grateful for the opportunity of observing the Universe from Maunakea, which has the cultural, historical and natural significance in Hawaii.

AI tools were used to suggest language improvements and to assist with refinement of the presentation of code used in the research process and reported in the manuscript. The GAI tool used was the web version of DeepSeek (\url{https://chat.deepseek.com/}). Responsibility for the final manuscript text lies entirely with the authors.

\end{acknowledgments}

\facilities{Euclid, HSC, Spitzer}

\software{astropy \citep{2013A&A...558A..33A,2018AJ....156..123A,2022ApJ...935..167A},
          EAZY \citep{Brammer08},
          FAST++ \citep{Kriek09},
          matplotlib,
          numpy}

\bibliography{sample701}{}

\begin{thebibliography}{}
\expandafter\ifx\csname natexlab\endcsname\relax\def\natexlab#1{#1}\fi
\providecommand{\url}[1]{\href{#1}{#1}}
\providecommand{\dodoi}[1]{doi:~\href{http://doi.org/#1}{\nolinkurl{#1}}}
\providecommand{\doeprint}[1]{\href{http://ascl.net/#1}{\nolinkurl{http://ascl.net/#1}}}
\providecommand{\doarXiv}[1]{\href{https://arxiv.org/abs/#1}{\nolinkurl{https://arxiv.org/abs/#1}}}

\bibitem[{H. {Aihara} {et~al.}(2018){Aihara}, {Armstrong}, {Bickerton},
  {Bosch}, {Coupon}, {Furusawa}, {Hayashi}, {Ikeda}, {Kamata}, {Karoji},
  {Kawanomoto}, {Koike}, {Komiyama}, {Lang}, {Lupton}, {Mineo}, {Miyatake},
  {Miyazaki}, {Morokuma}, {Obuchi}, {Oishi}, {Okura}, {Price}, {Takata},
  {Tanaka}, {Tanaka}, {Tanaka}, {Uchida}, {Uraguchi}, {Utsumi}, {Wang},
  {Yamada}, {Yamanoi}, {Yasuda}, {Arimoto}, {Chiba}, {Finet}, {Fujimori},
  {Fujimoto}, {Furusawa}, {Goto}, {Goulding}, {Gunn}, {Harikane}, {Hattori},
  {Hayashi}, {He{\l}miniak}, {Higuchi}, {Hikage}, {Ho}, {Hsieh}, {Huang},
  {Huang}, {Imanishi}, {Iwata}, {Jaelani}, {Jian}, {Kashikawa}, {Katayama},
  {Kojima}, {Konno}, {Koshida}, {Kusakabe}, {Leauthaud}, {Lee}, {Lin}, {Lin},
  {Mandelbaum}, {Matsuoka}, {Medezinski}, {Miyama}, {Momose}, {More}, {More},
  {Mukae}, {Murata}, {Murayama}, {Nagao}, {Nakata}, {Niida}, {Niikura},
  {Nishizawa}, {Oguri}, {Okabe}, {Ono}, {Onodera}, {Onoue}, {Ouchi}, {Pyo},
  {Shibuya}, {Shimasaku}, {Simet}, {Speagle}, {Spergel}, {Strauss}, {Sugahara},
  {Sugiyama}, {Suto}, {Suzuki}, {Tait}, {Takada}, {Terai}, {Toba}, {Turner},
  {Uchiyama}, {Umetsu}, {Urata}, {Usuda}, {Yeh}, \&
  {Yuma}}]{2018PASJ...70S...8A}
{Aihara}, H., {Armstrong}, R., {Bickerton}, S., {et~al.} 2018,
  \bibinfo{title}{{First data release of the Hyper Suprime-Cam Subaru Strategic
  Program},} \pasj, 70, S8, \dodoi{10.1093/pasj/psx081}

\bibitem[{H. {Aihara} {et~al.}(2019){Aihara}, {AlSayyad}, {Ando}, {Armstrong},
  {Bosch}, {Egami}, {Furusawa}, {Furusawa}, {Goulding}, {Harikane}, {Hikage},
  {Ho}, {Hsieh}, {Huang}, {Ikeda}, {Imanishi}, {Ito}, {Iwata}, {Jaelani},
  {Kakuma}, {Kawana}, {Kikuta}, {Kobayashi}, {Koike}, {Komiyama}, {Li},
  {Liang}, {Lin}, {Luo}, {Lupton}, {Lust}, {MacArthur}, {Matsuoka}, {Mineo},
  {Miyatake}, {Miyazaki}, {More}, {Murata}, {Namiki}, {Nishizawa}, {Oguri},
  {Okabe}, {Okamoto}, {Okura}, {Ono}, {Onodera}, {Onoue}, {Osato}, {Ouchi},
  {Shibuya}, {Strauss}, {Sugiyama}, {Suto}, {Takada}, {Takagi}, {Takata},
  {Takita}, {Tanaka}, {Terai}, {Toba}, {Uchiyama}, {Utsumi}, {Wang}, {Wang}, \&
  {Yamada}}]{2019PASJ...71..114A}
{Aihara}, H., {AlSayyad}, Y., {Ando}, M., {et~al.} 2019,
  \bibinfo{title}{{Second data release of the Hyper Suprime-Cam Subaru
  Strategic Program},} \pasj, 71, 114, \dodoi{10.1093/pasj/psz103}

\bibitem[{H. {Aihara} {et~al.}(2022){Aihara}, {AlSayyad}, {Ando}, {Armstrong},
  {Bosch}, {Egami}, {Furusawa}, {Furusawa}, {Harasawa}, {Harikane}, {Hsieh},
  {Ikeda}, {Ito}, {Iwata}, {Kodama}, {Koike}, {Kokubo}, {Komiyama}, {Li},
  {Liang}, {Lin}, {Lupton}, {Lust}, {MacArthur}, {Mawatari}, {Mineo},
  {Miyatake}, {Miyazaki}, {More}, {Morishima}, {Murayama}, {Nakajima},
  {Nakata}, {Nishizawa}, {Oguri}, {Okabe}, {Okura}, {Ono}, {Osato}, {Ouchi},
  {Pan}, {Plazas Malag{\'o}n}, {Price}, {Reed}, {Rykoff}, {Shibuya},
  {Simunovic}, {Strauss}, {Sugimori}, {Suto}, {Suzuki}, {Takada}, {Takagi},
  {Takata}, {Takita}, {Tanaka}, {Tang}, {Taranu}, {Terai}, {Toba}, {Turner},
  {Uchiyama}, {Vijarnwannaluk}, {Waters}, {Yamada}, {Yamamoto}, \&
  {Yamashita}}]{2022PASJ...74..247A}
{Aihara}, H., {AlSayyad}, Y., {Ando}, M., {et~al.} 2022, \bibinfo{title}{{Third
  data release of the Hyper Suprime-Cam Subaru Strategic Program},} \pasj, 74,
  247, \dodoi{10.1093/pasj/psab122}

\bibitem[{F. {Allard} {et~al.}(2012){Allard}, {Homeier}, \&
  {Freytag}}]{2012RSPTA..370.2765A}
{Allard}, F., {Homeier}, D., \& {Freytag}, B. 2012, \bibinfo{title}{{Models of
  very-low-mass stars, brown dwarfs and exoplanets},} Philosophical
  Transactions of the Royal Society of London Series A, 370, 2765,
  \dodoi{10.1098/rsta.2011.0269}

\bibitem[{ {Astropy Collaboration} {et~al.}(2013){Astropy Collaboration},
  {Robitaille}, {Tollerud}, {Greenfield}, {Droettboom}, {Bray}, {Aldcroft},
  {Davis}, {Ginsburg}, {Price-Whelan}, {Kerzendorf}, {Conley}, {Crighton},
  {Barbary}, {Muna}, {Ferguson}, {Grollier}, {Parikh}, {Nair}, {Unther},
  {Deil}, {Woillez}, {Conseil}, {Kramer}, {Turner}, {Singer}, {Fox}, {Weaver},
  {Zabalza}, {Edwards}, {Azalee Bostroem}, {Burke}, {Casey}, {Crawford},
  {Dencheva}, {Ely}, {Jenness}, {Labrie}, {Lim}, {Pierfederici}, {Pontzen},
  {Ptak}, {Refsdal}, {Servillat}, \& {Streicher}}]{2013A&A...558A..33A}
{Astropy Collaboration}, {Robitaille}, T.~P., {Tollerud}, E.~J., {et~al.} 2013,
  \bibinfo{title}{{Astropy: A community Python package for astronomy},} \aap,
  558, A33, \dodoi{10.1051/0004-6361/201322068}

\bibitem[{ {Astropy Collaboration} {et~al.}(2018){Astropy Collaboration},
  {Price-Whelan}, {Sip{\H{o}}cz}, {G{\"u}nther}, {Lim}, {Crawford}, {Conseil},
  {Shupe}, {Craig}, {Dencheva}, {Ginsburg}, {VanderPlas}, {Bradley},
  {P{\'e}rez-Su{\'a}rez}, {de Val-Borro}, {Aldcroft}, {Cruz}, {Robitaille},
  {Tollerud}, {Ardelean}, {Babej}, {Bach}, {Bachetti}, {Bakanov}, {Bamford},
  {Barentsen}, {Barmby}, {Baumbach}, {Berry}, {Biscani}, {Boquien}, {Bostroem},
  {Bouma}, {Brammer}, {Bray}, {Breytenbach}, {Buddelmeijer}, {Burke},
  {Calderone}, {Cano Rodr{\'\i}guez}, {Cara}, {Cardoso}, {Cheedella}, {Copin},
  {Corrales}, {Crichton}, {D'Avella}, {Deil}, {Depagne}, {Dietrich}, {Donath},
  {Droettboom}, {Earl}, {Erben}, {Fabbro}, {Ferreira}, {Finethy}, {Fox},
  {Garrison}, {Gibbons}, {Goldstein}, {Gommers}, {Greco}, {Greenfield},
  {Groener}, {Grollier}, {Hagen}, {Hirst}, {Homeier}, {Horton}, {Hosseinzadeh},
  {Hu}, {Hunkeler}, {Ivezi{\'c}}, {Jain}, {Jenness}, {Kanarek}, {Kendrew},
  {Kern}, {Kerzendorf}, {Khvalko}, {King}, {Kirkby}, {Kulkarni}, {Kumar},
  {Lee}, {Lenz}, {Littlefair}, {Ma}, {Macleod}, {Mastropietro}, {McCully},
  {Montagnac}, {Morris}, {Mueller}, {Mumford}, {Muna}, {Murphy}, {Nelson},
  {Nguyen}, {Ninan}, {N{\"o}the}, {Ogaz}, {Oh}, {Parejko}, {Parley}, {Pascual},
  {Patil}, {Patil}, {Plunkett}, {Prochaska}, {Rastogi}, {Reddy Janga},
  {Sabater}, {Sakurikar}, {Seifert}, {Sherbert}, {Sherwood-Taylor}, {Shih},
  {Sick}, {Silbiger}, {Singanamalla}, {Singer}, {Sladen}, {Sooley},
  {Sornarajah}, {Streicher}, {Teuben}, {Thomas}, {Tremblay}, {Turner},
  {Terr{\'o}n}, {van Kerkwijk}, {de la Vega}, {Watkins}, {Weaver}, {Whitmore},
  {Woillez}, {Zabalza}, \& {Astropy Contributors}}]{2018AJ....156..123A}
{Astropy Collaboration}, {Price-Whelan}, A.~M., {Sip{\H{o}}cz}, B.~M., {et~al.}
  2018, \bibinfo{title}{{The Astropy Project: Building an Open-science Project
  and Status of the v2.0 Core Package},} \aj, 156, 123,
  \dodoi{10.3847/1538-3881/aabc4f}

\bibitem[{ {Astropy Collaboration} {et~al.}(2022){Astropy Collaboration},
  {Price-Whelan}, {Lim}, {Earl}, {Starkman}, {Bradley}, {Shupe}, {Patil},
  {Corrales}, {Brasseur}, {N{\"o}the}, {Donath}, {Tollerud}, {Morris},
  {Ginsburg}, {Vaher}, {Weaver}, {Tocknell}, {Jamieson}, {van Kerkwijk},
  {Robitaille}, {Merry}, {Bachetti}, {G{\"u}nther}, {Aldcroft},
  {Alvarado-Montes}, {Archibald}, {B{\'o}di}, {Bapat}, {Barentsen},
  {Baz{\'a}n}, {Biswas}, {Boquien}, {Burke}, {Cara}, {Cara}, {Conroy},
  {Conseil}, {Craig}, {Cross}, {Cruz}, {D'Eugenio}, {Dencheva}, {Devillepoix},
  {Dietrich}, {Eigenbrot}, {Erben}, {Ferreira}, {Foreman-Mackey}, {Fox},
  {Freij}, {Garg}, {Geda}, {Glattly}, {Gondhalekar}, {Gordon}, {Grant},
  {Greenfield}, {Groener}, {Guest}, {Gurovich}, {Handberg}, {Hart},
  {Hatfield-Dodds}, {Homeier}, {Hosseinzadeh}, {Jenness}, {Jones}, {Joseph},
  {Kalmbach}, {Karamehmetoglu}, {Ka{\l}uszy{\'n}ski}, {Kelley}, {Kern},
  {Kerzendorf}, {Koch}, {Kulumani}, {Lee}, {Ly}, {Ma}, {MacBride}, {Maljaars},
  {Muna}, {Murphy}, {Norman}, {O'Steen}, {Oman}, {Pacifici}, {Pascual},
  {Pascual-Granado}, {Patil}, {Perren}, {Pickering}, {Rastogi}, {Roulston},
  {Ryan}, {Rykoff}, {Sabater}, {Sakurikar}, {Salgado}, {Sanghi}, {Saunders},
  {Savchenko}, {Schwardt}, {Seifert-Eckert}, {Shih}, {Jain}, {Shukla}, {Sick},
  {Simpson}, {Singanamalla}, {Singer}, {Singhal}, {Sinha}, {Sip{\H{o}}cz},
  {Spitler}, {Stansby}, {Streicher}, {{\v{S}}umak}, {Swinbank}, {Taranu},
  {Tewary}, {Tremblay}, {de Val-Borro}, {Van Kooten}, {Vasovi{\'c}}, {Verma},
  {de Miranda Cardoso}, {Williams}, {Wilson}, {Winkel}, {Wood-Vasey}, {Xue},
  {Yoachim}, {Zhang}, {Zonca}, \& {Astropy Project
  Contributors}}]{2022ApJ...935..167A}
{Astropy Collaboration}, {Price-Whelan}, A.~M., {Lim}, P.~L., {et~al.} 2022,
  \bibinfo{title}{{The Astropy Project: Sustaining and Growing a
  Community-oriented Open-source Project and the Latest Major Release (v5.0) of
  the Core Package},} \apj, 935, 167, \dodoi{10.3847/1538-4357/ac7c74}

\bibitem[{P.~S. {Behroozi} {et~al.}(2013){Behroozi}, {Wechsler}, \&
  {Conroy}}]{2013ApJ...770...57B}
{Behroozi}, P.~S., {Wechsler}, R.~H., \& {Conroy}, C. 2013,
  \bibinfo{title}{{The Average Star Formation Histories of Galaxies in Dark
  Matter Halos from z = 0-8},} \apj, 770, 57,
  \dodoi{10.1088/0004-637X/770/1/57}

\bibitem[{G.~B. {Brammer} \& P.~G. {van Dokkum}(2007){Brammer} \& {van
  Dokkum}}]{2007ApJ...654L.107B}
{Brammer}, G.~B., \& {van Dokkum}, P.~G. 2007, \bibinfo{title}{{The Density and
  Spectral Energy Distributions of Red Galaxies at z
  \raisebox{-0.5ex}\textasciitilde 3.7},} \apjl, 654, L107,
  \dodoi{10.1086/511305}

\bibitem[{G.~B. {Brammer} {et~al.}(2008){Brammer}, {van Dokkum}, \&
  {Coppi}}]{Brammer08}
{Brammer}, G.~B., {van Dokkum}, P.~G., \& {Coppi}, P. 2008,
  \bibinfo{title}{EAZY: A Fast, Public Photometric Redshift Code,} ApJ, 686,
  1503, \dodoi{10.1086/591786}

\bibitem[{G.~B. {Brammer} {et~al.}(2009){Brammer}, {Whitaker}, {van Dokkum},
  {Marchesini}, {Labb{\'e}}, {Franx}, {Kriek}, {Quadri}, {Illingworth}, {Lee},
  {Muzzin}, \& {Rudnick}}]{2009ApJ...706L.173B}
{Brammer}, G.~B., {Whitaker}, K.~E., {van Dokkum}, P.~G., {et~al.} 2009,
  \bibinfo{title}{{The Dead Sequence: A Clear Bimodality in Galaxy Colors from
  z = 0 to z = 2.5},} \apjl, 706, L173, \dodoi{10.1088/0004-637X/706/1/L173}

\bibitem[{G. {Bruzual} \& S. {Charlot}(2003){Bruzual} \&
  {Charlot}}]{2003MNRAS.344.1000B}
{Bruzual}, G., \& {Charlot}, S. 2003, \bibinfo{title}{{Stellar population
  synthesis at the resolution of 2003},} \mnras, 344, 1000,
  \dodoi{10.1046/j.1365-8711.2003.06897.x}

\bibitem[{E. {Bulbul} {et~al.}(2024){Bulbul}, {Liu}, {Kluge}, {Zhang},
  {Sanders}, {Bahar}, \& et~al.}]{2024A&A...685A.106B}
{Bulbul}, E., {Liu}, A., {Kluge}, M., {et~al.} 2024, \bibinfo{title}{{The
  SRG/eROSITA All-Sky Survey},} \aap, 685, A106,
  \dodoi{10.1051/0004-6361/202348264}

\bibitem[{D. {Calzetti} {et~al.}(2000){Calzetti}, {Armus}, {Bohlin}, {Kinney},
  {Koornneef}, \& {Storchi-Bergmann}}]{Calzetti00}
{Calzetti}, D., {Armus}, L., {Bohlin}, R.~C., {et~al.} 2000,
  \bibinfo{title}{The Dust Content and Opacity of Actively Star-Forming
  Galaxies,} ApJ, 533, 682, \dodoi{10.1086/308692}

\bibitem[{M. {Cappellari} {et~al.}(2011){Cappellari}, {Emsellem},
  {Krajnovi{\'c}}, {McDermid}, {Scott}, {Verdoes Kleijn}, {Young}, {Alatalo},
  {Bacon}, {Blitz}, {Bois}, {Bournaud}, {Bureau}, {Davies}, {Davis}, {de
  Zeeuw}, {Duc}, {Khochfar}, {Kuntschner}, {Lablanche}, {Morganti}, {Naab},
  {Oosterloo}, {Sarzi}, {Serra}, \& {Weijmans}}]{2011MNRAS.413..813C}
{Cappellari}, M., {Emsellem}, E., {Krajnovi{\'c}}, D., {et~al.} 2011,
  \bibinfo{title}{{The ATLAS$^{3D}$ project - I. A volume-limited sample of 260
  nearby early-type galaxies: science goals and selection criteria},} \mnras,
  413, 813, \dodoi{10.1111/j.1365-2966.2010.18174.x}

\bibitem[{A.~C. Carnall {et~al.}(2023)Carnall, McLure, Dunlop,
  {et~al.}}]{Carnall23}
Carnall, A.~C., McLure, R.~J., Dunlop, J.~S., {et~al.} 2023, \bibinfo{title}{A
  Massive, Dead Galaxy 700 Million Years after the Big Bang,} Nature, 619, 716,
  \dodoi{10.1038/s41586-023-06028-1}

\bibitem[{G. {Chabrier}(2003){Chabrier}}]{2003PASP..115..763C}
{Chabrier}, G. 2003, \bibinfo{title}{{Galactic Stellar and Substellar Initial
  Mass Function},} \pasp, 115, 763, \dodoi{10.1086/376392}

\bibitem[{A. {Cimatti} {et~al.}(2004){Cimatti}, {Daddi}, {Renzini}, {Cassata},
  {Vanzella}, {Pozzetti}, {Cristiani}, {Fontana}, {Rodighiero}, {Mignoli}, \&
  {Zamorani}}]{2004Natur.430..184C}
{Cimatti}, A., {Daddi}, E., {Renzini}, A., {et~al.} 2004, \bibinfo{title}{{Old
  galaxies in the young Universe},} \nat, 430, 184, \dodoi{10.1038/nature02668}

\bibitem[{A. {Cimatti} {et~al.}(2008){Cimatti}, {Cassata}, {Pozzetti}, {Kurk},
  {Mignoli}, {Renzini}, {Daddi}, {Bolzonella}, {Brusa}, {Rodighiero},
  {Dickinson}, {Franceschini}, {Zamorani}, {Berta}, {Rosati}, \&
  {Halliday}}]{2008A&A...482...21C}
{Cimatti}, A., {Cassata}, P., {Pozzetti}, L., {et~al.} 2008,
  \bibinfo{title}{{GMASS ultradeep spectroscopy of galaxies at z
  \raisebox{-0.5ex}\textasciitilde 2. II. Superdense passive galaxies: how did
  they form and evolve?},} \aap, 482, 21, \dodoi{10.1051/0004-6361:20078739}

\bibitem[{ {CSST Collaboration} {et~al.}(2026){CSST Collaboration}, {Gong},
  {Miao}, {Zhan}, {Li}, {Shangguan}, {Li}, {Liu}, {Chen}, {Yuan}, {Zhou},
  {Liu}, {Yu}, {Ji}, {Qi}, {Liu}, {Dai}, {Wang}, {Zheng}, {Hao}, {Dou}, {Ao},
  {Lin}, {Zhang}, {Wang}, {Sun}, {Li}, {Li}, {Xu}, {Li}, {Li}, {Wu}, {Zhang},
  {Wang}, {Bai}, {Cai}, {Cai}, {Cao}, {Chan}, {Chang}, {Chen}, {Chen}, {Chen},
  {Chen}, {Cui}, {Dong}, {Du}, {Duan}, {Fan}, {Fan}, {Fan}, {Fan}, {Fang},
  {Fu}, {Fu}, {Fu}, {Gao}, {Gu}, {Gu}, {Guo}, {Han}, {Hu}, {Huang}, {Ho},
  {Jiang}, {Jiang}, {Jing}, {Kang}, {Kong}, {Li}, {Li}, {Li}, {Li}, {Li}, {Li},
  {Liao}, {Lin}, {Liu}, {Liu}, {Liu}, {Liu}, {Mao}, {Mao}, {Meng}, {Pang},
  {Peng}, {Peng}, {Shan}, {Shen}, {Shen}, {Shen}, {Shi}, {Shi}, {Tan}, {Tian},
  {Wang}, {Wang}, {Wang}, {Wang}, {Wu}, {Wu}, {Wu}, {Xu}, {Xue}, {Xue}, {Yang},
  {Yang}, {Yao}, {Yuan}, {Yuan}, {Zhang}, {Zhang}, {Zhang}, {Zhang}, {Zhang},
  {Zhao}, {Zhao}, {Zhong}, {Zhong}, {Zhou}, {Zhu}, \&
  {Zu}}]{2026SCPMA..6939501C}
{CSST Collaboration}, {Gong}, Y., {Miao}, H., {et~al.} 2026,
  \bibinfo{title}{{Introduction to the Chinese Space Station Survey Telescope
  (CSST)},} Science China Physics, Mechanics, and Astronomy, 69, 239501,
  \dodoi{10.1007/s11433-025-2809-0}

\bibitem[{M.~C. {Cushing} {et~al.}(2005){Cushing}, {Rayner}, \&
  {Vacca}}]{2005ApJ...623.1115C}
{Cushing}, M.~C., {Rayner}, J.~T., \& {Vacca}, W.~D. 2005, \bibinfo{title}{{An
  Infrared Spectroscopic Sequence of M, L, and T Dwarfs},} \apj, 623, 1115,
  \dodoi{10.1086/428040}

\bibitem[{E. {Daddi} {et~al.}(2004){Daddi}, {Cimatti}, {Renzini}, {Fontana},
  {Mignoli}, {Pozzetti}, {Tozzi}, \& {Zamorani}}]{Daddi04}
{Daddi}, E., {Cimatti}, A., {Renzini}, A., {et~al.} 2004, \bibinfo{title}{A New
  Photometric Technique for the Joint Selection of Star-Forming and Passive
  Galaxies at $1.4 \lesssim z \lesssim 2.5$,} ApJ, 617, 746,
  \dodoi{10.1086/425569}

\bibitem[{I. Davidzon {et~al.}(2017)Davidzon, Ilbert, Laigle,
  {et~al.}}]{Davidzon17}
Davidzon, I., Ilbert, O., Laigle, C., {et~al.} 2017, \bibinfo{title}{The
  COSMOS2015 Galaxy Stellar Mass Function: 1 < z < 6 and the Role of Quiescent
  Galaxies,} A\&A, 605, A70, \dodoi{10.1051/0004-6361/201730419}

\bibitem[{U. {Dudzevi{\v{c}}i{\=u}}t{\.e}
  {et~al.}(2020){Dudzevi{\v{c}}i{\=u}}t{\.e}, {Smail}, {Swinbank}, {Stach},
  {Almaini}, {da Cunha}, {An}, {Arumugam}, {Birkin}, {Blain},
  {et~al.}}]{2020MNRAS.494.3828D}
{Dudzevi{\v{c}}i{\=u}}t{\.e}, U., {Smail}, I., {Swinbank}, A.~M., {et~al.}
  2020, \bibinfo{title}{{An ALMA survey of the SCUBA-2 CLS UDS field: Physical
  properties of 707 Sub-millimetre Galaxies},} \mnras, 494, 3828,
  \dodoi{10.1093/mnras/staa769}

\bibitem[{ {Euclid Collaboration}(2024){Euclid Collaboration}}]{Euclid24}
{Euclid Collaboration}. 2024, \bibinfo{title}{Euclid. I. Overview of the Euclid
  Mission,} A\&A, 692, A1, \dodoi{10.1051/0004-6361/202450001}

\bibitem[{ {Euclid Collaboration} {et~al.}(2026{\natexlab{a}}){Euclid
  Collaboration}, {Gasparetto}, {Merlin}, {Castellano}, {Romelli}, {Lepinzan},
  {K{\"u}mmel}, \& et~al.}]{2026arXiv261116825G}
{Euclid Collaboration}, {Gasparetto}, T., {Merlin}, E., {et~al.}
  2026{\natexlab{a}}, \bibinfo{title}{{Euclid Data Release 1 (DR1): Multi-band
  photometry validation on COSMOS extragalactic sources},} arXiv e-prints,
  arXiv:2611.16825, \dodoi{10.48550/arXiv.2611.16825}

\bibitem[{ {Euclid Collaboration} {et~al.}(2022){Euclid Collaboration},
  {Moneti}, {McCracken}, {Shuntov}, {Kauffmann}, {Capak}, {Davidzon}, {Ilbert},
  {Scarlata}, {Toft}, {Weaver}, {Chary}, {Cuby}, {Faisst}, {Masters},
  {McPartland}, {Mobasher}, {Sanders}, {Scaramella}, {Stern}, {Szapudi},
  {Teplitz}, {Zalesky}, {Amara}, {Auricchio}, {Bodendorf}, {Bonino},
  {Branchini}, {Brau-Nogue}, {Brescia}, {Brinchmann}, {Capobianco}, {Carbone},
  {Carretero}, {Castander}, {Castellano}, {Cavuoti}, {Cimatti}, {Cledassou},
  {Congedo}, {Conselice}, {Conversi}, {Copin}, {Corcione}, {Costille},
  {Cropper}, {Da Silva}, {Degaudenzi}, {Douspis}, {Dubath}, {Duncan}, {Dupac},
  {Dusini}, {Farrens}, {Ferriol}, {Fosalba}, {Frailis}, {Franceschi}, {Fumana},
  {Garilli}, {Gillis}, {Giocoli}, {Granett}, {Grazian}, {Grupp}, {Haugan},
  {Hoekstra}, {Holmes}, {Hormuth}, {Hudelot}, {Jahnke}, {Kermiche},
  {Kiessling}, {Kilbinger}, {Kitching}, {Kohley}, {K{\"u}mmel}, {Kunz},
  {Kurki-Suonio}, {Ligori}, {Lilje}, {Lloro}, {Maiorano}, {Mansutti},
  {Marggraf}, {Markovic}, {Marulli}, {Massey}, {Maurogordato}, {Meneghetti},
  {Merlin}, {Meylan}, {Moresco}, {Moscardini}, {Munari}, {Niemi}, {Padilla},
  {Paltani}, {Pasian}, {Pedersen}, {Pires}, {Poncet}, {Popa}, {Pozzetti},
  {Raison}, {Rebolo}, {Rhodes}, {Rix}, {Roncarelli}, {Rossetti}, {Saglia},
  {Schneider}, {Secroun}, {Seidel}, {Serrano}, {Sirignano}, {Sirri}, {Stanco},
  {Tallada-Cresp{\'\i}}, {Taylor}, {Tereno}, {Toledo-Moreo}, {Torradeflot},
  {Wang}, {Welikala}, {Weller}, {Zamorani}, {Zoubian}, {Andreon}, {Bardelli},
  {Camera}, {Graci{\'a}-Carpio}, {Medinaceli}, {Mei}, {Polenta}, {Romelli},
  {Sureau}, {Tenti}, {Vassallo}, {Zacchei}, {Zucca}, {Baccigalupi},
  {Balaguera-Antol{\'\i}nez}, {Bernardeau}, {Biviano}, {Bolzonella}, {Bozzo},
  {Burigana}, {Cabanac}, {Cappi}, {Carvalho}, {Casas}, {Castignani},
  {Colodro-Conde}, {Coupon}, {Courtois}, {Di Ferdinando}, {Farina}, {Finelli},
  {Flose-Reimberg}, {Fotopoulou}, {Galeotta}, {Ganga}, {Garcia-Bellido},
  {Gaztanaga}, {Gozaliasl}, {Hook}, {Joachimi}, {Kansal}, {Keihanen},
  {Kirkpatrick}, {Lindholm}, {Mainetti}, {Maino}, {Maoli}, {Martinelli},
  {Martinet}, {Maturi}, {Metcalf}, {Morgante}, {Morisset}, {Nucita},
  {Patrizii}, {Potter}, {Renzi}, {Riccio}, {S{\'a}nchez}, {Sapone}, {Schirmer},
  {Schultheis}, {Scottez}, {Sefusatti}, {Teyssier}, {Tubio}, {Tutusaus},
  {Valiviita}, {Viel}, \& {Hildebrandt}}]{2022A&A...658A.126E}
{Euclid Collaboration}, {Moneti}, A., {McCracken}, H.~J., {et~al.} 2022,
  \bibinfo{title}{{Euclid preparation. XVII. Cosmic Dawn Survey: Spitzer Space
  Telescope observations of the Euclid deep fields and calibration fields},}
  \aap, 658, A126, \dodoi{10.1051/0004-6361/202142361}

\bibitem[{ {Euclid Collaboration} {et~al.}(2025{\natexlab{a}}){Euclid
  Collaboration}, {Mellier}, {Abdurro'uf}, {Acevedo Barroso}, {Ach{\'u}carro},
  {Adamek}, {Adam}, {Addison}, {Aghanim}, {Aguena}, {Ajani}, {Akrami},
  {Al-Bahlawan}, {Alavi}, {Albuquerque}, {Alestas}, {Alguero}, {Allaoui},
  {Allen}, {Allevato}, {Alonso-Tetilla}, {Altieri}, {Alvarez-Candal}, {Alvi},
  {Amara}, {Amendola}, {Amiaux}, {Andika}, {Andreon}, {Andrews}, {Angora},
  {Angulo}, {Annibali}, {Anselmi}, {Anselmi}, {Arcari}, {Archidiacono},
  {Aric{\`o}}, {Arnaud}, {Arnouts}, {Asgari}, {Asorey}, {Atayde}, {Atek},
  {Atrio-Barandela}, {Aubert}, {Aubourg}, {Auphan}, {Auricchio}, {Aussel},
  {Aussel}, {Avelino}, {Avgoustidis}, {Avila}, {Awan}, {Azzollini},
  {Baccigalupi}, {Bachelet}, {Bacon}, {Baes}, {Bagley}, {Bahr-Kalus},
  {Balaguera-Antolinez}, {Balbinot}, {Balcells}, {Baldi}, {Baldry}, {Balestra},
  {Ballardini}, {Ballester}, {Balogh}, {Ba{\~n}ados}, {Barbier}, {Bardelli},
  {Baron}, {Barreiro}, {Barrena}, {Barriere}, {Barros}, {Barthelemy},
  {Bartolo}, {Basset}, {Battaglia}, {Battisti}, {Baugh}, {Baumont},
  {Bazzanini}, {Beaulieu}, {Beckmann}, {Belikov}, {Bel}, {Bellagamba}, {Bella},
  {Bellini}, {Benabed}, {Bender}, {Benevento}, {Bennett}, {Benson},
  {Bergamini}, {Bermejo-Climent}, {Bernardeau}, {Bertacca}, {Berthe},
  {Berthier}, {Bethermin}, {Beutler}, {Bevillon}, {Bhargava}, {Bhatawdekar},
  {Bianchi}, {Bisigello}, {Biviano}, {Blake}, {Blanchard}, {Blazek}, {Blot},
  {Bosco}, {Bodendorf}, {Boenke}, {B{\"o}hringer}, {Boldrini}, {Bolzonella},
  {Bonchi}, {Bonici}, {Bonino}, {Bonino}, {Bonvin}, {Bon}, {Booth}, {Borgani},
  {Borlaff}, {Borsato}, {Bose}, {Botticella}, {Boucaud}, {Bouche}, {Boucher},
  {Boutigny}, {Bouvard}, {Bouwens}, {Bouy}, {Bowler}, {Bozza}, {Bozzo},
  {Branchini}, {Brando}, {Brau-Nogue}, {Brekke}, {Bremer}, {Brescia}, {Breton},
  {Brinchmann}, {Brinckmann}, {Brockley-Blatt}, {Brodwin}, {Brouard}, {Brown},
  {Bruton}, {Bucko}, {Buddelmeijer}, {Buenadicha}, {Buitrago}, {Burger},
  {Burigana}, {Busillo}, {Busonero}, {Cabanac}, {Cabayol-Garcia}, {Cagliari},
  {Caillat}, {Caillat}, {Calabrese}, {Calabro}, {Calderone}, {Calura}, {Camacho
  Quevedo}, {Camera}, {Campos}, {Ca{\~n}as-Herrera}, {Candini}, {Cantiello},
  {Capobianco}, {Cappellaro}, {Cappelluti}, {Cappi}, {Caputi}, {Cara},
  {Carbone}, {Cardone}, {Carella}, {Carlberg}, {Carle}, {Carminati}, {Caro},
  {Carrasco}, {Carretero}, {Carrilho}, {Carron Duque}, \&
  {Carry}}]{2025A&A...697A...1E}
{Euclid Collaboration}, {Mellier}, Y., {Abdurro'uf}, {et~al.}
  2025{\natexlab{a}}, \bibinfo{title}{{Euclid: I. Overview of the Euclid
  mission},} \aap, 697, A1, \dodoi{10.1051/0004-6361/202450810}

\bibitem[{ {Euclid Collaboration} {et~al.}(2025{\natexlab{b}}){Euclid
  Collaboration}, {Aussel}, {Tereno}, {Schirmer}, {Alguero}, {Altieri},
  {Balbinot}, {de Boer}, {Casenove}, {Corcho-Caballero}, {Furusawa},
  {Furusawa}, {Hudson}, {Jahnke}, {Libet}, {Macias-Perez}, {Masoumzadeh},
  {Mohr}, {Odier}, {Scott}, {Vassallo}, {Verdoes Kleijn}, {Zacchei}, {Aghanim},
  {Amara}, {Andreon}, {Auricchio}, {Awan}, {Azzollini}, {Baccigalupi}, {Baldi},
  {Balestra}, {Bardelli}, {Basset}, {Battaglia}, {Belikov}, {Bender},
  {Biviano}, {Bonchi}, {Bonino}, {Branchini}, {Brescia}, {Brinchmann},
  {Camera}, {Ca{\~n}as-Herrera}, {Capobianco}, {Carbone}, {Cardone},
  {Carretero}, {Casas}, {Castander}, {Castellano}, {Castignani}, {Cavuoti},
  {Chambers}, {Cimatti}, {Colodro-Conde}, {Congedo}, {Conselice}, {Conversi},
  {Copin}, {Courbin}, {Courtois}, {Cropper}, {Cuby}, {Da Silva}, {da Silva},
  {Degaudenzi}, {de Jong}, {De Lucia}, {Di Giorgio}, {Dinis}, {Dolding},
  {Dole}, {Douspis}, {Dubath}, {Duncan}, {Dupac}, {Dusini}, {Ealet},
  {Escoffier}, {Fabricius}, {Farina}, {Farinelli}, {Faustini}, {Ferriol},
  {Fotopoulou}, {Fourmanoit}, {Frailis}, {Franceschi}, {Franzetti}, {Galeotta},
  {George}, {Gillard}, {Gillis}, {Giocoli}, {G{\'o}mez-Alvarez},
  {Gracia-Carpio}, {Granett}, {Grazian}, {Grupp}, {Guzzo}, {Gwyn}, {Haugan},
  {Herent}, {Hoar}, {Hoekstra}, {Holliman}, {Holmes}, {Hook}, {Hormuth},
  {Hornstrup}, {Hudelot}, {Ili{\'c}}, {Jhabvala}, {Joachimi}, {Keih{\"a}nen},
  {Kermiche}, {Kiessling}, {Kubik}, {Kuijken}, {K{\"u}mmel}, {Kunz},
  {Kurki-Suonio}, {Lahav}, {Le Boulc'h}, {Le Brun}, {Le Mignant}, {Liebing},
  {Ligori}, {Lilje}, {Lindholm}, {Lloro}, {Mainetti}, {Maino}, {Maiorano},
  {Mansutti}, {Marcin}, {Marggraf}, {Markovic}, {Martinelli}, {Martinet},
  {Marulli}, {Massey}, {Maurogordato}, {McCracken}, {Medinaceli}, {Mei},
  {Melchior}, {Mellier}, {Meneghetti}, {Merlin}, {Meylan}, {Mora}, {Moresco},
  {Morris}, {Moscardini}, {Mourre}, {Nakajima}, {Neissner}, {Nichol}, {Niemi},
  {Nightingale}, {Nutma}, {Padilla}, {Paltani}, {Pasian}, {Peacock},
  {Pedersen}, {Percival}, {Pettorino}, {Pires}, {Polenta}, {Pollack}, {Poncet},
  {Popa}, {Pozzetti}, {Racca}, {Raison}, {Rebolo}, {Renzi}, {Rhodes}, {Riccio},
  {Rix}, {Romelli}, {Roncarelli}, {Rossetti}, {Rusholme}, {Saglia}, {Sakr},
  {S{\'a}nchez}, {Sapone}, {Sartoris}, {Sauvage}, {Schewtschenko}, {Schneider},
  {Scodeggio}, {Secroun}, {Sefusatti}, \& {Seidel}}]{2025arXiv250315302E}
{Euclid Collaboration}, {Aussel}, H., {Tereno}, I., {et~al.}
  2025{\natexlab{b}}, \bibinfo{title}{{Euclid Quick Data Release (Q1) -- Data
  release overview},} arXiv e-prints, arXiv:2503.15302,
  \dodoi{10.48550/arXiv.2503.15302}

\bibitem[{ {Euclid Collaboration} {et~al.}(2025{\natexlab{c}}){Euclid
  Collaboration}, {Romelli}, {K{\"u}mmel}, {Dole}, {Gracia-Carpio}, {Merlin},
  {Galeotta}, {Fang}, {Castellano}, {Caro}, {Soubrie}, {Maurin}, {Cabanac},
  {Dimauro}, {Huertas-Company}, {Lepinzan}, {Vassallo}, {Walmsley},
  {Zinchenko}, {Boucaud}, {Calabro}, {Roscani}, {Tramacere}, {Douspis},
  {Fontana}, {Aghanim}, {Altieri}, {Amara}, {Andreon}, {Auricchio}, {Aussel},
  {Baccigalupi}, {Baldi}, {Balestra}, {Bardelli}, {Basset}, {Battaglia},
  {Belikov}, {Biviano}, {Bonchi}, {Bonino}, {Branchini}, {Brescia},
  {Brinchmann}, {Camera}, {Ca{\~n}as-Herrera}, {Capobianco}, {Carbone},
  {Carretero}, {Casas}, {Castander}, {Castignani}, {Cavuoti}, {Chambers},
  {Cimatti}, {Colodro-Conde}, {Congedo}, {Conselice}, {Conversi}, {Copin},
  {Courbin}, {Courtois}, {Cropper}, {Cuby}, {Da Silva}, {da Silva},
  {Degaudenzi}, {de la Torre}, {De Lucia}, {Di Giorgio}, {Dubath}, {Duncan},
  {Dupac}, {Dusini}, {Escoffier}, {Fabricius}, {Farina}, {Farinelli},
  {Faustini}, {Ferriol}, {Finelli}, {Fotopoulou}, {Fourmanoit}, {Frailis},
  {Franceschi}, {George}, {Gillard}, {Gillis}, {Giocoli}, {Granett}, {Grazian},
  {Grupp}, {Gwyn}, {Haugan}, {Hoar}, {Hoekstra}, {Holmes}, {Hook}, {Hormuth},
  {Hornstrup}, {Jahnke}, {Jhabvala}, {Joachimi}, {Keih{\"a}nen}, {Kermiche},
  {Kiessling}, {Kilbinger}, {Kubik}, {Kuijken}, {Kunz}, {Kurki-Suonio},
  {Laureijs}, {Le Boulc'h}, {Le Brun}, {Le Mignant}, {Liebing}, {Ligori},
  {Lilje}, {Lindholm}, {Lloro}, {Mainetti}, {Maino}, {Maiorano}, {Mansutti},
  {Marcin}, {Marggraf}, {Martinelli}, {Martinet}, {Marulli}, {Massey},
  {Maurogordato}, {McCracken}, {Medinaceli}, {Mei}, {Melchior}, {Mellier},
  {Meneghetti}, {Meylan}, {Mora}, {Moresco}, {Moscardini}, {Nakajima},
  {Neissner}, {Nichol}, {Niemi}, {Nightingale}, {Padilla}, {Paltani}, {Pasian},
  {Pedersen}, {Percival}, {Pettorino}, {Pires}, {Polenta}, {Poncet}, {Popa},
  {Pozzetti}, {Racca}, {Raison}, {Renzi}, {Rhodes}, {Riccio}, {Roncarelli},
  {Rossetti}, {Saglia}, {Sakr}, {S{\'a}nchez}, {Sapone}, {Sartoris},
  {Schewtschenko}, {Schirmer}, {Schneider}, {Scodeggio}, {Secroun},
  {Sefusatti}, {Seidel}, {Seiffert}, {Serrano}, {Simon}, {Sirignano}, {Sirri},
  {Spurio Mancini}, {Stanco}, {Steinwagner}, {Tallada-Cresp{\'\i}},
  {Tavagnacco}, {Taylor}, {Teplitz}, {Tereno}, {Tessore}, {Toft},
  {Toledo-Moreo}, {Torradeflot}, {Tsyganov}, {Tutusaus}, {Valentijn},
  {Valenziano}, {Valiviita}, {Verdoes Kleijn}, \&
  {Veropalumbo}}]{2025arXiv250315305E}
{Euclid Collaboration}, {Romelli}, E., {K{\"u}mmel}, M., {et~al.}
  2025{\natexlab{c}}, \bibinfo{title}{{Euclid Quick Data Release (Q1): From
  images to multiwavelength catalogues: the Euclid MERge Processing Function},}
  arXiv e-prints, arXiv:2503.15305, \dodoi{10.48550/arXiv.2503.15305}

\bibitem[{ {Euclid Collaboration} {et~al.}(2025{\natexlab{d}}){Euclid
  Collaboration}, {McPartland}, {Zalesky}, {Weaver}, {Toft}, {Sanders},
  {Mobasher}, {Suzuki}, {Szapudi}, {Valdes}, {Murphree}, {Chartab}, {Allen},
  {Taamoli}, {Eisenhardt}, {Arnouts}, {Atek}, {Brinchmann}, {Castellano},
  {Chary}, {Chavez Ortiz}, {Cuby}, {Finkelstein}, {Goto}, {Gwyn}, {Harikane},
  {Inoue}, {McCracken}, {Mohr}, {Oesch}, {Ouchi}, {Oguri}, {Rhodes},
  {Rottgering}, {Sawicki}, {Scaramella}, {Scarlata}, {Silverman}, {Stern},
  {Teplitz}, {Shuntov}, {Altieri}, {Amara}, {Andreon}, {Auricchio}, {Aussel},
  {Baccigalupi}, {Baldi}, {Bardelli}, {Bender}, {Bonino}, {Branchini},
  {Brescia}, {Camera}, {Capobianco}, {Carbone}, {Carretero}, {Casas},
  {Castander}, {Castignani}, {Cavuoti}, {Cimatti}, {Colodro-Conde}, {Congedo},
  {Conselice}, {Conversi}, {Copin}, {Courbin}, {Courtois}, {da Silva},
  {Degaudenzi}, {de}, {di}, {Dinis}, {Douspis}, {Dubath}, {Dupac}, {Dusini},
  {Fabricius}, {Farina}, {Farrens}, {Ferriol}, {Fotopoulou}, {Frailis},
  {Franceschi}, {Fumana}, {Galeotta}, {Garilli}, {George}, {Gillis}, {Giocoli},
  {Grazian}, {Grupp}, {Guzzo}, {Hoekstra}, {Holmes}, {Hook}, {Hormuth},
  {Hornstrup}, {Hudelot}, {Jahnke}, {Keihanen}, {Kermiche}, {Kiessling},
  {Kilbinger}, {Kitching}, {Kubik}, {Kunz}, {Kurki-Suonio}, {Lilje},
  {Lindholm}, {Lloro}, {Mainetti}, {Maiorano}, {Mansutti}, {Marggraf},
  {Markovic}, {Martinelli}, {Martinet}, {Marulli}, {Massey}, {Maurogordato},
  {Medinaceli}, {Mei}, {Melchior}, {Mellier}, {Meneghetti}, {Merlin}, {Meylan},
  {Moresco}, {Moscardini}, {Munari}, {Nakajima}, {Neissner}, {Niemi},
  {Nightingale}, {Padilla}, {Paltani}, {Pasian}, {Pedersen}, {Percival},
  {Pettorino}, {Polenta}, {Poncet}, {Popa}, {Pozzetti}, {Raison}, {Rebolo},
  {Renzi}, {Riccio}, {Romelli}, {Roncarelli}, {Rossetti}, {Saglia}, {Sakr},
  {Sanchez}, {Sapone}, {Sartoris}, {Schirmer}, {Schneider}, {Schrabback},
  {Secroun}, {Seidel}, {Serrano}, {Sirignano}, {Sirri}, {Stanco},
  {Steinwagner}, {Surace}, {Tallada-Crespi}, {Tavagnacco}, {Tereno},
  {Toledo-Moreo}, {Torradeflot}, {Tutusaus}, {Valentijn}, {Valenziano},
  {Vassallo}, {Veropalumbo}, {Wang}, {Weller}, {Zamorani}, {Zoubian}, {Zucca},
  {Biviano}, {Bolzonella}, {Boucaud}, {Bozzo}, {Burigana}, {di Ferdinando},
  {Farinelli}, {Gracia-Carpio}, {Mauri}, {Scottez}, {Tenti}, {Viel},
  {Wiesmann}, {Akrami}, {Allevato}, \& {Anselmi}}]{2025A&A...695A.259E}
{Euclid Collaboration}, {McPartland}, C.~J.~R., {Zalesky}, L., {et~al.}
  2025{\natexlab{d}}, \bibinfo{title}{{Euclid preparation: LXIV. The Cosmic
  Dawn Survey (DAWN) of the Euclid Deep and Auxiliary Fields},} \aap, 695,
  A259, \dodoi{10.1051/0004-6361/202451849}

\bibitem[{ {Euclid Collaboration} {et~al.}(2026{\natexlab{b}}){Euclid
  Collaboration}, {Zalesky}, {Weaver}, {McPartland}, {Murphree}, {Valdes},
  {Jespersen}, {Taamoli}, {Chartab}, {Allen}, {Barrow}, {Sanders}, {Toft},
  {Mobasher}, {Szapudi}, {Altieri}, {Amara}, {Andreon}, {Auricchio},
  {Baccigalupi}, {Baldi}, {Bardelli}, {Battaglia}, {Biviano}, {Bonino},
  {Branchini}, {Brescia}, {Brinchmann}, {Caillat}, {Camera},
  {Ca{\~n}as-Herrera}, {Capobianco}, {Carbone}, {Carretero}, {Casas},
  {Castander}, {Castellano}, {Castignani}, {Cavuoti}, {Chambers}, {Cimatti},
  {Colodro-Conde}, {Congedo}, {Conselice}, {Conversi}, {Copin}, {Courbin},
  {Courtois}, {Da Silva}, {Degaudenzi}, {De Lucia}, {Di Giorgio}, {Dole},
  {Dubath}, {Duncan}, {Dupac}, {Dusini}, {Ealet}, {Escoffier}, {Farina},
  {Farinelli}, {Farrens}, {Faustini}, {Ferriol}, {Finelli}, {Fosalba},
  {Fotopoulou}, {Frailis}, {Franceschi}, {Fumana}, {George}, {Gillis},
  {Giocoli}, {Gracia-Carpio}, {Grazian}, {Grupp}, {Gwyn}, {Haugan}, {Holmes},
  {Hook}, {Hormuth}, {Hornstrup}, {Jahnke}, {Jhabvala}, {Joachimi},
  {Keih{\"a}nen}, {Kermiche}, {Kiessling}, {Kubik}, {Kuijken}, {K{\"u}mmel},
  {Kunz}, {Kurki-Suonio}, {Le Brun}, {Le Mignant}, {Ligori}, {Lilje},
  {Lindholm}, {Lloro}, {Mainetti}, {Maino}, {Maiorano}, {Mansutti}, {Marggraf},
  {Markovic}, {Martinelli}, {Martinet}, {Marulli}, {Massey}, {Maurogordato},
  {McCracken}, {Medinaceli}, {Mei}, {Mellier}, {Meneghetti}, {Merlin},
  {Meylan}, {Mora}, {Moresco}, {Moscardini}, {Nakajima}, {Neissner}, {Niemi},
  {Nightingale}, {Padilla}, {Paltani}, {Pasian}, {Pedersen}, {Pettorino},
  {Polenta}, {Poncet}, {Popa}, {Pozzetti}, {Raison}, {Rebolo}, {Renzi},
  {Rhodes}, {Riccio}, {Romelli}, {Roncarelli}, {Saglia}, {Sakr}, {Sapone},
  {Sartoris}, {Schewtschenko}, {Schirmer}, {Schneider}, {Schrabback},
  {Secroun}, {Sefusatti}, {Seidel}, {Serrano}, {Simon}, {Sirignano}, {Sirri},
  {Stanco}, {Starck}, {Steinwagner}, {Tallada-Cresp{\'\i}}, {Tavagnacco},
  {Taylor}, {Teplitz}, {Tereno}, {Toledo-Moreo}, {Torradeflot}, {Tsyganov},
  {Tutusaus}, {Valenziano}, {Valiviita}, {Vassallo}, {Verdoes Kleijn},
  {Veropalumbo}, {Wang}, {Weller}, {Zacchei}, {Zamorani}, {Zucca},
  {Bolzonella}, {Bozzo}, {Burigana}, {Calabrese}, {Di Ferdinando}, {Escartin
  Vigo}, {Gabarra}, {Matthew}, {Mauri}, {Pezzotta}, {P{\"o}ntinen}, {Porciani},
  {Scottez}, {Tenti}, {Viel}, {Wiesmann}, {Akrami}, {Allevato}, {Andika},
  {Anselmi}, {Archidiacono}, {Atrio-Barandela}, \&
  {Ballardini}}]{2026A&A...708A.104E}
{Euclid Collaboration}, {Zalesky}, L., {Weaver}, J.~R., {et~al.}
  2026{\natexlab{b}}, \bibinfo{title}{{Euclid preparation: LXXXVI. Cosmic Dawn
  Survey: Evolution of the galaxy stellar mass function across 0.2 < z
  {\ensuremath{\leq}} 6.5 measured over 10 square degrees},} \aap, 708, A104,
  \dodoi{10.1051/0004-6361/202555728}

\bibitem[{S.~M. {Faber} {et~al.}(2007){Faber}, {Willmer}, {Wolf}, {Koo},
  {Weiner}, {Newman}, \& et~al.}]{2007ApJ...665..265F}
{Faber}, S.~M., {Willmer}, C.~N.~A., {Wolf}, C., {et~al.} 2007,
  \bibinfo{title}{{Galaxy Luminosity Functions to z\~{}1 from DEEP2 and
  COMBO-17: Implications for Red Galaxy Formation},} \apj, 665, 265,
  \dodoi{10.1086/519294}

\bibitem[{N. {Gehrels}(1986){Gehrels}}]{1986ApJ...303..336G}
{Gehrels}, N. 1986, \bibinfo{title}{{Confidence Limits for Small Numbers of
  Events in Astrophysical Data},} \apj, 303, 336, \dodoi{10.1086/164079}

\bibitem[{J.-S. {Huang} {et~al.}(2011){Huang}, {Zheng}, {Rigopoulou}, {Magdis},
  {Fazio}, \& {Wang}}]{2011ApJ...742L..13H}
{Huang}, J.-S., {Zheng}, X.~Z., {Rigopoulou}, D., {et~al.} 2011,
  \bibinfo{title}{{Four IRAC Sources with an Extremely Red H - [3.6] Color:
  Passive or Dusty Galaxies at z > 4.5?},} \apjl, 742, L13,
  \dodoi{10.1088/2041-8205/742/1/L13}

\bibitem[{S. {Huang} {et~al.}(2018){Huang}, {Leauthaud}, {Murata}, {Bosch},
  {Price}, {Lupton}, {Mandelbaum}, {Lackner}, {Bickerton}, {Miyazaki},
  {Coupon}, \& {Tanaka}}]{2018PASJ...70S...6H}
{Huang}, S., {Leauthaud}, A., {Murata}, R., {et~al.} 2018,
  \bibinfo{title}{{Characterization and photometric performance of the Hyper
  Suprime-Cam Software Pipeline},} \pasj, 70, S6, \dodoi{10.1093/pasj/psx126}

\bibitem[{O. {Ilbert} {et~al.}(2013){Ilbert}, {McCracken}, {Le F{\`e}vre},
  {Capak}, {Dunlop}, {Karim}, {Renzini}, {Caputi}, {Boissier}, {Arnouts}, \&
  et~al.}]{2013A&A...556A..55I}
{Ilbert}, O., {McCracken}, H.~J., {Le F{\`e}vre}, O., {et~al.} 2013,
  \bibinfo{title}{{Mass assembly in quiescent and star-forming galaxies since z
  {\ensuremath{\simeq}} 4 from UltraVISTA},} \aap, 556, A55,
  \dodoi{10.1051/0004-6361/201321100}

\bibitem[{{\v{Z}}. {Ivezi{\'c}} {et~al.}(2019){Ivezi{\'c}}, {Kahn}, {Tyson},
  {Abel}, {Acosta}, {Allsman}, {Alonso}, {AlSayyad}, {Anderson}, {Andrew},
  {Angel}, {Angeli}, {Ansari}, {Antilogus}, {Araujo}, {Armstrong}, {Arndt},
  {Astier}, {Aubourg}, {Auza}, {Axelrod}, {Bard}, {Barr}, {Barrau}, {Bartlett},
  {Bauer}, {Bauman}, {Baumont}, {Bechtol}, {Bechtol}, {Becker}, {Becla},
  {Beldica}, {Bellavia}, {Bianco}, {Biswas}, {Blanc}, {Blazek}, {Blandford},
  {Bloom}, {Bogart}, {Bond}, {Booth}, {Borgland}, {Borne}, {Bosch}, {Boutigny},
  {Brackett}, {Bradshaw}, {Brandt}, {Brown}, {Bullock}, {Burchat}, {Burke},
  {Cagnoli}, {Calabrese}, {Callahan}, {Callen}, {Carlin}, {Carlson},
  {Chandrasekharan}, {Charles-Emerson}, {Chesley}, {Cheu}, {Chiang}, {Chiang},
  {Chirino}, {Chow}, {Ciardi}, {Claver}, {Cohen-Tanugi}, {Cockrum}, {Coles},
  {Connolly}, {Cook}, {Cooray}, {Covey}, {Cribbs}, {Cui}, {Cutri}, {Daly},
  {Daniel}, {Daruich}, {Daubard}, {Daues}, {Dawson}, {Delgado}, {Dellapenna},
  {de Peyster}, {de Val-Borro}, {Digel}, {Doherty}, {Dubois},
  {Dubois-Felsmann}, {Durech}, {Economou}, {Eifler}, {Eracleous}, {Emmons},
  {Fausti Neto}, {Ferguson}, {Figueroa}, {Fisher-Levine}, {Focke}, {Foss},
  {Frank}, {Freemon}, {Gangler}, {Gawiser}, {Geary}, {Gee}, {Geha}, {Gessner},
  {Gibson}, {Gilmore}, {Glanzman}, {Glick}, {Goldina}, {Goldstein}, {Goodenow},
  {Graham}, {Gressler}, {Gris}, {Guy}, {Guyonnet}, {Haller}, {Harris},
  {Hascall}, {Haupt}, {Hernandez}, {Herrmann}, {Hileman}, {Hoblitt}, {Hodgson},
  {Hogan}, {Howard}, {Huang}, {Huffer}, {Ingraham}, {Innes}, {Jacoby}, {Jain},
  {Jammes}, {Jee}, {Jenness}, {Jernigan}, {Jevremovi{\'c}}, {Johns}, {Johnson},
  {Johnson}, {Jones}, {Juramy-Gilles}, {Juri{\'c}}, {Kalirai}, {Kallivayalil},
  {Kalmbach}, {Kantor}, {Karst}, {Kasliwal}, {Kelly}, {Kessler}, {Kinnison},
  {Kirkby}, {Knox}, {Kotov}, {Krabbendam}, {Krughoff}, {Kub{\'a}nek},
  {Kuczewski}, {Kulkarni}, {Ku}, {Kurita}, {Lage}, {Lambert}, {Lange},
  {Langton}, {Le Guillou}, {Levine}, {Liang}, {Lim}, {Lintott}, {Long},
  {Lopez}, {Lotz}, {Lupton}, {Lust}, {MacArthur}, {Mahabal}, {Mandelbaum},
  {Markiewicz}, {Marsh}, {Marshall}, {Marshall}, {May}, {McKercher}, {McQueen},
  {Meyers}, {Migliore}, {Miller}, \& {Mills}}]{2019ApJ...873..111I}
{Ivezi{\'c}}, {\v{Z}}., {Kahn}, S.~M., {Tyson}, J.~A., {et~al.} 2019,
  \bibinfo{title}{{LSST: From Science Drivers to Reference Design and
  Anticipated Data Products},} \apj, 873, 111, \dodoi{10.3847/1538-4357/ab042c}

\bibitem[{M. {Kriek} {et~al.}(2009){Kriek}, {van Dokkum}, {Labb{\'e}}, {Franx},
  {Illingworth}, {Marchesini}, \& {Quadri}}]{Kriek09}
{Kriek}, M., {van Dokkum}, P.~G., {Labb{\'e}}, I., {et~al.} 2009,
  \bibinfo{title}{An Ultra-Deep Near-Infrared Spectrum of a Compact Quiescent
  Galaxy at $z=2.2$,} ApJ, 700, 221, \dodoi{10.1088/0004-637X/700/1/221}

\bibitem[{M. {Krumpe} {et~al.}(2015){Krumpe}, {Miyaji}, {Brunner}, {Hanami},
  {Ishigaki}, {Takagi}, {Markowitz}, {Goto}, {Malkan}, {Matsuhara}, {Pearson},
  {Ueda}, \& {Wada}}]{2015MNRAS.446..911K}
{Krumpe}, M., {Miyaji}, T., {Brunner}, H., {et~al.} 2015,
  \bibinfo{title}{{Chandra survey in the AKARI North Ecliptic Pole Deep Field -
  I. X-ray data, point-like source catalogue, sensitivity maps, and number
  counts},} \mnras, 446, 911, \dodoi{10.1093/mnras/stu2010}

\bibitem[{I. {Labb{\'e}} {et~al.}(2005){Labb{\'e}}, {Huang}, {Franx},
  {Rudnick}, {Barmby}, {Daddi}, {van Dokkum}, {Fazio}, {F{\"o}rster Schreiber},
  {Moorwood}, {Rix}, {R{\"o}ttgering}, {Trujillo}, \& {van der
  Werf}}]{2005ApJ...624L..81L}
{Labb{\'e}}, I., {Huang}, J., {Franx}, M., {et~al.} 2005, \bibinfo{title}{{IRAC
  Mid-Infrared Imaging of the Hubble Deep Field-South: Star Formation Histories
  and Stellar Masses of Red Galaxies at z>2},} \apjl, 624, L81,
  \dodoi{10.1086/430700}

\bibitem[{R. Laureijs {et~al.}(2011)Laureijs, Amiaux, Arduini,
  {et~al.}}]{Laureijs11}
Laureijs, R., Amiaux, J., Arduini, S., {et~al.} 2011, \bibinfo{title}{Euclid
  Definition Study Report,} arXiv e-prints.
\newblock \doarXiv{1110.3193}

\bibitem[{C.-P. {Ma} {et~al.}(2014){Ma}, {Greene}, {McConnell}, {Janish},
  {Blakeslee}, {Thomas}, \& {Murphy}}]{2014ApJ...795..158M}
{Ma}, C.-P., {Greene}, J.~E., {McConnell}, N., {et~al.} 2014,
  \bibinfo{title}{{The MASSIVE Survey. I. A Volume-limited Integral-field
  Spectroscopic Study of the Most Massive Early-type Galaxies within 108 Mpc},}
  \apj, 795, 158, \dodoi{10.1088/0004-637X/795/2/158}

\bibitem[{P. {Madau} \& M. {Dickinson}(2014){Madau} \& {Dickinson}}]{Madau14}
{Madau}, P., \& {Dickinson}, M. 2014, \bibinfo{title}{Cosmic Star-Formation
  History,} Annual Review of Astronomy and Astrophysics, 52, 415,
  \dodoi{10.1146/annurev-astro-081811-125615}

\bibitem[{A.~W.~S. Man {et~al.}(2018)Man, Toft, {et~al.}}]{Man18}
Man, A. W.~S., Toft, S., {et~al.} 2018, \bibinfo{title}{The Formation and
  Evolution of Massive Quiescent Galaxies,} Nature Astronomy, 2, 695

\bibitem[{D. Marchesini {et~al.}(2009)Marchesini, van Dokkum,
  F{\"o}rster~Schreiber, Franx, Labb{\'e}, \& Wuyts}]{Marchesini09}
Marchesini, D., van Dokkum, P.~G., F{\"o}rster~Schreiber, N.~M., {et~al.} 2009,
  \bibinfo{title}{The Evolution of the Stellar Mass Function of Galaxies from z
  = 4.0 and the First Comprehensive Analysis of Its Uncertainties,} ApJ, 701,
  1765, \dodoi{10.1088/0004-637X/701/2/1765}

\bibitem[{E. {Merlin} {et~al.}(2015){Merlin}, {Fontana}, {Ferguson}, {Dunlop},
  {Elbaz}, {Bourne}, {Bruce}, {Buitrago}, {Castellano}, {Schreiber}, {Grazian},
  {McLure}, {Okumura}, {Shu}, {Wang}, {Amor{\'\i}n}, {Boutsia}, {Cappelluti},
  {Comastri}, {Derriere}, {Faber}, \& {Santini}}]{2015A&A...582A..15M}
{Merlin}, E., {Fontana}, A., {Ferguson}, H.~C., {et~al.} 2015,
  \bibinfo{title}{{T-PHOT: A new code for PSF-matched, prior-based,
  multiwavelength extragalactic deconfusion photometry},} \aap, 582, A15,
  \dodoi{10.1051/0004-6361/201526471}

\bibitem[{E. {Merlin} {et~al.}(2016){Merlin}, {Bourne}, {Castellano},
  {Ferguson}, {Wang}, {Derriere}, {Dunlop}, {Elbaz}, \&
  {Fontana}}]{2016A&A...595A..97M}
{Merlin}, E., {Bourne}, N., {Castellano}, M., {et~al.} 2016,
  \bibinfo{title}{{T-PHOT version 2.0: Improved algorithms for background
  subtraction, local convolution, kernel registration, and new options},} \aap,
  595, A97, \dodoi{10.1051/0004-6361/201628751}

\bibitem[{T. {Miyaji} {et~al.}(2024){Miyaji}, {Bravo-Navarro}, {D{\'\i}az
  Tello}, {Krumpe}, {Herrera-Endoqui}, {Hieda}, {Takagi}, {Oi}, {Shogaki},
  {Matsuura}, {Kim}, {Malkan}, {Hwang}, {Kim}, {Ishigaki}, {Hanami}, {Kim},
  {Ohyama}, {Goto}, \& {Matsuhara}}]{2024A&A...689A..83M}
{Miyaji}, T., {Bravo-Navarro}, B.~A., {D{\'\i}az Tello}, J., {et~al.} 2024,
  \bibinfo{title}{{Chandra Survey in the AKARI deep field at the North Ecliptic
  Pole: Optical and near-infrared identifications of X-ray sources},} \aap,
  689, A83, \dodoi{10.1051/0004-6361/202450453}

\bibitem[{A. {Muzzin} {et~al.}(2013){Muzzin}, {Marchesini}, {Stefanon},
  {Franx}, {McCracken}, {Milvang-Jensen}, {Dunlop}, {Fynbo}, {Brammer},
  {Labb{\'e}}, \& {van Dokkum}}]{Muzzin13}
{Muzzin}, A., {Marchesini}, D., {Stefanon}, M., {et~al.} 2013,
  \bibinfo{title}{The Evolution of the Stellar Mass Functions of Star-Forming
  and Quiescent Galaxies to $z=4$ from the COSMOS/UltraVISTA Survey,} ApJ, 777,
  18, \dodoi{10.1088/0004-637X/777/1/18}

\bibitem[{T. Nanayakkara {et~al.}(2024)Nanayakkara, Glazebrook, Kacprzak,
  {et~al.}}]{Nanayakkara24}
Nanayakkara, T., Glazebrook, K., Kacprzak, G.~G., {et~al.} 2024,
  \bibinfo{title}{Spectroscopic Confirmation of Massive Quiescent Galaxies at
  High Redshift with JWST,} ApJ, 961, L15

\bibitem[{H.~T. {Nguyen} {et~al.}(2010){Nguyen}, {Schulz}, {Levenson},
  {Amblard}, {Arumugam}, {Aussel}, {Babbedge}, {Blain}, {Bock}, {Boselli},
  {Buat}, {Castro-Rodriguez}, {Cava}, {Chanial}, {Chapin}, {Clements},
  {Conley}, {Conversi}, {Cooray}, {Dowell}, {Dwek}, {Eales}, {Elbaz}, {Fox},
  {Franceschini}, {Gear}, {Glenn}, {Griffin}, {Halpern}, {Hatziminaoglou},
  {Ibar}, {Isaak}, {Ivison}, {Lagache}, {Lu}, {Madden}, {Maffei}, {Mainetti},
  {Marchetti}, {Marsden}, {Marshall}, {O'Halloran}, {Oliver}, {Omont}, {Page},
  {Panuzzo}, {Papageorgiou}, {Pearson}, {Perez Fournon}, {Pohlen}, {Rangwala},
  {Rigopoulou}, {Rizzo}, {Roseboom}, {Rowan-Robinson}, {Scott}, {Seymour},
  {Shupe}, {Smith}, {Stevens}, {Symeonidis}, {Trichas}, {Tugwell}, {Vaccari},
  {Valtchanov}, {Vigroux}, {Wang}, {Ward}, {Wiebe}, {Wright}, {Xu}, \&
  {Zemcov}}]{2010A&A...518L...5N}
{Nguyen}, H.~T., {Schulz}, B., {Levenson}, L., {et~al.} 2010,
  \bibinfo{title}{{HerMES: The SPIRE confusion limit},} \aap, 518, L5,
  \dodoi{10.1051/0004-6361/201014680}

\bibitem[{J.~B. {Oke} \& J.~E. {Gunn}(1983){Oke} \& {Gunn}}]{Oke83}
{Oke}, J.~B., \& {Gunn}, J.~E. 1983, \bibinfo{title}{Secondary Standard Stars
  for Absolute Spectrophotometry,} ApJ, 266, 713, \dodoi{10.1086/160817}

\bibitem[{Y.-J. {Peng} {et~al.}(2010){Peng}, {Lilly}, {Kova{\v{c}}},
  {Bolzonella}, {Pozzetti}, {Renzini}, {Zamorani}, {Ilbert}, {Knobel},
  {Iovino}, {Maier}, {Cucciati}, {Tasca}, {Carollo}, {Silverman}, {Kampczyk},
  {de Ravel}, {Sanders}, {Scoville}, {Contini}, {Mainieri}, {Scodeggio},
  {Kneib}, {Le F{\`e}vre}, {Bardelli}, {Bongiorno}, {Caputi}, {Coppa}, {dela
  Torre}, {de la Torre}, {Franzetti}, {Garilli}, {Kampczyk}, {Knobel},
  {Lamareille}, {Le Borgne}, {Le Brun}, {Mignoli}, {Pello}, {Perez-Montero},
  {Ricciardelli}, {Tanaka}, {Tresse}, {Vergani}, {Welikala}, \&
  {Zucca}}]{Peng10}
{Peng}, Y.-J., {Lilly}, S.~J., {Kova{\v{c}}}, K., {et~al.} 2010,
  \bibinfo{title}{Mass and Environment as Drivers of Galaxy Evolution in SDSS
  and zCOSMOS and the Origin of the Schechter Function,} ApJ, 721, 193,
  \dodoi{10.1088/0004-637X/721/1/193}

\bibitem[{A. {Poliszczuk} {et~al.}(2021){Poliszczuk}, {Krakowski}, {Ma{\l}ek},
  {Bilicki}, {Goto}, {Malkan}, {Matsuhara}, {Pearson}, {Pollo}, \&
  {Solarz}}]{2021A&A...651A.108P}
{Poliszczuk}, A., {Krakowski}, T., {Ma{\l}ek}, K., {et~al.} 2021,
  \bibinfo{title}{{Active galactic nuclei catalog from the AKARI NEP-Wide
  field},} \aap, 651, A108, \dodoi{10.1051/0004-6361/202040219}

\bibitem[{M. {Polletta} {et~al.}(2007){Polletta}, {Tajer}, {Maraschi},
  {Trinchieri}, {Lonsdale}, {Chiappetti}, {Andreon}, {Pierre}, {Le F{\`e}vre},
  {Zamorani}, {Maccagni}, {Garcet}, {Surdej}, {Franceschini}, {Alloin},
  {Shupe}, {Surace}, {Fang}, {Rowan-Robinson}, {Smith}, \&
  {Tresse}}]{2007ApJ...663...81P}
{Polletta}, M., {Tajer}, M., {Maraschi}, L., {et~al.} 2007,
  \bibinfo{title}{{Spectral Energy Distributions of Hard X-Ray Selected Active
  Galactic Nuclei in the XMM-Newton Medium Deep Survey},} \apj, 663, 81,
  \dodoi{10.1086/518113}

\bibitem[{J.~T. {Rayner} {et~al.}(2009){Rayner}, {Cushing}, \&
  {Vacca}}]{2009ApJS..185..289R}
{Rayner}, J.~T., {Cushing}, M.~C., \& {Vacca}, W.~D. 2009, \bibinfo{title}{{The
  Infrared Telescope Facility (IRTF) Spectral Library: Cool Stars},} \apjs,
  185, 289, \dodoi{10.1088/0067-0049/185/2/289}

\bibitem[{P. {Saracco} {et~al.}(1999){Saracco}, {D'Odorico}, {Moorwood},
  {Buzzoni}, {Cuby}, \& {Lidman}}]{1999A&A...349..751S}
{Saracco}, P., {D'Odorico}, S., {Moorwood}, A., {et~al.} 1999,
  \bibinfo{title}{{IR colors and sizes of faint galaxies},} \aap, 349, 751,
  \dodoi{10.48550/arXiv.astro-ph/9908010}

\bibitem[{M. {Schmidt}(1968){Schmidt}}]{Schmidt68}
{Schmidt}, M. 1968, \bibinfo{title}{Space Distribution and Luminosity Functions
  of Quasi-Stellar Radio Sources,} ApJ, 151, 393, \dodoi{10.1086/149446}

\bibitem[{Y. {Shen} {et~al.}(2024){Shen}, {Zhuang}, {Li}, {Burgasser}, {Fan},
  {Greene}, {Narayan}, {Shapley}, {Sun}, {Wang}, \&
  {Yang}}]{2024arXiv240812713S}
{Shen}, Y., {Zhuang}, M.-Y., {Li}, J., {et~al.} 2024, \bibinfo{title}{{NEXUS:
  the North ecliptic pole EXtragalactic Unified Survey},} arXiv e-prints,
  arXiv:2408.12713, \dodoi{10.48550/arXiv.2408.12713}

\bibitem[{R. {Shirley} {et~al.}(2019){Shirley}, {Roehlly}, {Hurley}, {Buat},
  {Campos Varillas}, {Duivenvoorden}, {Duncan}, {Efstathiou}, {Farrah},
  {Gonz{\'a}lez Solares}, {Malek}, {Marchetti}, {McCheyne}, {Papadopoulos},
  {Pons}, {Scipioni}, {Vaccari}, \& {Oliver}}]{2019MNRAS.490..634S}
{Shirley}, R., {Roehlly}, Y., {Hurley}, P.~D., {et~al.} 2019,
  \bibinfo{title}{{HELP: a catalogue of 170 million objects, selected at
  0.36-4.5 {\ensuremath{\mu}}m, from 1270 deg$^{2}$ of prime extragalactic
  fields},} \mnras, 490, 634, \dodoi{10.1093/mnras/stz2509}

\bibitem[{R. {Shirley} {et~al.}(2021){Shirley}, {Duncan}, {Campos Varillas},
  {Hurley}, {Ma{\l}ek}, {Roehlly}, {Smith}, {Aussel}, {Bakx}, {Buat},
  {Burgarella}, {Christopher}, {Duivenvoorden}, {Eales}, {Efstathiou},
  {Gonz{\'a}lez Solares}, {Griffin}, {Jarvis}, {Faro}, {Marchetti}, {McCheyne},
  {Papadopoulos}, {Penner}, {Pons}, {Prescott}, {Rigby}, {Rottgering},
  {Saxena}, {Scudder}, {Vaccari}, {Wang}, \& {Oliver}}]{2021MNRAS.507..129S}
{Shirley}, R., {Duncan}, K., {Campos Varillas}, M.~C., {et~al.} 2021,
  \bibinfo{title}{{HELP: the Herschel Extragalactic Legacy Project},} \mnras,
  507, 129, \dodoi{10.1093/mnras/stab1526}

\bibitem[{N. {Skrzypek} {et~al.}(2016){Skrzypek}, {Warren}, \&
  {Faherty}}]{2016A&A...589A..49S}
{Skrzypek}, N., {Warren}, S.~J., \& {Faherty}, J.~K. 2016,
  \bibinfo{title}{{Photometric brown-dwarf classification. II. A homogeneous
  sample of 1361 L and T dwarfs brighter than J = 17.5 with accurate spectral
  types},} \aap, 589, A49, \dodoi{10.1051/0004-6361/201527359}

\bibitem[{H. {Spinrad} {et~al.}(1997){Spinrad}, {Dey}, {Stern}, {Dunlop},
  {Peacock}, {Jimenez}, \& {Windhorst}}]{1997ApJ...484..581S}
{Spinrad}, H., {Dey}, A., {Stern}, D., {et~al.} 1997, \bibinfo{title}{{LBDS
  53W091: An Old, Red Galaxy at z = 1.552},} \apj, 484, 581,
  \dodoi{10.1086/304381}

\bibitem[{C.~C. {Steidel} {et~al.}(1996){Steidel}, {Giavalisco}, {Pettini},
  {Dickinson}, \& {Adelberger}}]{1996ApJ...462L..17S}
{Steidel}, C.~C., {Giavalisco}, M., {Pettini}, M., {Dickinson}, M., \&
  {Adelberger}, K.~L. 1996, \bibinfo{title}{{Spectroscopic Confirmation of a
  Population of Normal Star-forming Galaxies at Redshifts Z > 3},} \apjl, 462,
  L17, \dodoi{10.1086/310029}

\bibitem[{D. {Stern} {et~al.}(2005){Stern}, {Eisenhardt}, {Gorjian},
  {Kochanek}, {Rieke}, {Rieke}, {Werner}, {Wright}, {Allen}, {Armus}, \&
  et~al.}]{2005ApJ...631..163S}
{Stern}, D., {Eisenhardt}, P., {Gorjian}, V., {et~al.} 2005,
  \bibinfo{title}{{Mid-Infrared Selection of Active Galaxies},} \apj, 631, 163,
  \dodoi{10.1086/432523}

\bibitem[{H. {Sun} {et~al.}(2026){Sun}, {Wang}, {Xu}, {Elbaz}, {Merlin},
  {Cheng}, {Daddi}, {Jin}, {Wang}, {Chen}, {Fontana}, {Gao}, {Huang},
  {Magnelli}, {Sangalli}, {Wang}, {Yang}, {Zhang}, \&
  {Zhou}}]{2026ApJS..285....1S}
{Sun}, H., {Wang}, T., {Xu}, K., {et~al.} 2026, \bibinfo{title}{{ULTIMATE
  Deblending. I. A 50-band Ultraviolet to Mid-infrared Photometric Catalog
  Combining Space- and Ground-based Data in the JWST/PRIMER Survey},} \apjs,
  285, 1, \dodoi{10.3847/1538-4365/ae69d2}

\bibitem[{M. {Tanaka} {et~al.}(2021){Tanaka}, {Ikeda}, {Murata}, {Takita},
  {Mineo}, {Koike}, {Okura}, \& {Harasawa}}]{2021PASJ...73..735T}
{Tanaka}, M., {Ikeda}, H., {Murata}, K., {et~al.} 2021, \bibinfo{title}{{Hyper
  Suprime-Cam Legacy Archive},} \pasj, 73, 735, \dodoi{10.1093/pasj/psab034}

\bibitem[{A.~J. {Taylor} {et~al.}(2023){Taylor}, {Barger}, {Cowie}, {Hasinger},
  {Hu}, \& {Songaila}}]{2023ApJS..266...24T}
{Taylor}, A.~J., {Barger}, A.~J., {Cowie}, L.~L., {et~al.} 2023,
  \bibinfo{title}{{HEROES: The Hawaii eROSITA Ecliptic Pole Survey Catalog},}
  \apjs, 266, 24, \dodoi{10.3847/1538-4365/accd70}

\bibitem[{S. {Toft} {et~al.}(2005){Toft}, {van Dokkum}, {Franx}, {Thompson},
  {Illingworth}, {Bouwens}, \& {Kriek}}]{2005ApJ...624L...9T}
{Toft}, S., {van Dokkum}, P., {Franx}, M., {et~al.} 2005,
  \bibinfo{title}{{Distant Red Galaxies in the Hubble Ultra Deep Field},}
  \apjl, 624, L9, \dodoi{10.1086/430346}

\bibitem[{F. Valentino {et~al.}(2023)Valentino, D'Eugenio, Ji,
  {et~al.}}]{Valentino23}
Valentino, F., D'Eugenio, F., Ji, Z., {et~al.} 2023, \bibinfo{title}{An
  Abundant Population of Red Compact Galaxies 3 Billion Years after the Big
  Bang,} ApJ, 947, 20

\bibitem[{A. {van der Wel} {et~al.}(2016){van der Wel}, {Noeske}, {Bezanson},
  {Pacifici}, {Gallazzi}, {Franx}, {Mu{\~n}oz-Mateos}, {Bell}, {Brammer},
  {Charlot}, {Chauk{\'e}}, {Labb{\'e}}, {Maseda}, {Muzzin}, {Rix}, {Sobral},
  {van de Sande}, {van Dokkum}, {Wild}, \& {Wolf}}]{2016ApJS..223...29V}
{van der Wel}, A., {Noeske}, K., {Bezanson}, R., {et~al.} 2016,
  \bibinfo{title}{{The VLT LEGA-C Spectroscopic Survey: The Physics of Galaxies
  at a Lookback Time of 7 Gyr},} \apjs, 223, 29,
  \dodoi{10.3847/0067-0049/223/2/29}

\bibitem[{T. {Wang} {et~al.}(2016){Wang}, {Elbaz}, {Schreiber}, {Pannella},
  {Shu}, {Willner}, {Ashby}, {Huang}, {Fontana}, {Dekel}, {Daddi}, {Ferguson},
  {Dunlop}, {Ciesla}, {Koekemoer}, {Giavalisco}, {Boutsia}, {Finkelstein},
  {Juneau}, {Barro}, {Koo}, {Micha{\l}owski}, {Orellana}, {Lu}, {Castellano},
  {Bourne}, {Buitrago}, {Santini}, {Faber}, {Hathi}, {Lucas}, \&
  {P{\'e}rez-Gonz{\'a}lez}}]{2016ApJ...816...84W}
{Wang}, T., {Elbaz}, D., {Schreiber}, C., {et~al.} 2016,
  \bibinfo{title}{{Infrared Color Selection of Massive Galaxies at z > 3},}
  \apj, 816, 84, \dodoi{10.3847/0004-637X/816/2/84}

\bibitem[{T. {Wang} {et~al.}(2019){Wang}, {Schreiber}, {Elbaz}, {Yoshimura},
  {Kohno}, {Shu}, {Yamaguchi}, {Pannella}, {Franco}, {Huang}, {Lim}, \&
  {Wang}}]{2019Natur.572..211W}
{Wang}, T., {Schreiber}, C., {Elbaz}, D., {et~al.} 2019, \bibinfo{title}{{A
  dominant population of optically invisible massive galaxies in the early
  Universe},} \nat, 572, 211, \dodoi{10.1038/s41586-019-1452-4}

\bibitem[{T. {Wang} {et~al.}(2025){Wang}, {Sun}, {Zhou}, {Xu}, {Cheng}, {Li},
  {Chen}, {Mo}, {Dekel}, {Yang}, {Wang}, {Chen}, {Zheng}, {Cai}, {Elbaz},
  {Dai}, \& {Huang}}]{2025ApJ...988L..35W}
{Wang}, T., {Sun}, H., {Zhou}, L., {et~al.} 2025, \bibinfo{title}{{JWST/MIRI
  Reveals the True Number Density of Massive Galaxies in the Early Universe},}
  \apjl, 988, L35, \dodoi{10.3847/2041-8213/adebe7}

\bibitem[{W. {Wang} {et~al.}(2026){Wang}, {Cantalupo}, {Galbiati}, {Travascio},
  {Pensabene}, {Steidel}, \& et~al.}]{2026A&A...711A..84W}
{Wang}, W., {Cantalupo}, S., {Galbiati}, M., {et~al.} 2026, \bibinfo{title}{{A
  quiescent galaxy in a gas-rich cosmic web node at z\~{}3},} \aap, 711, A84,
  \dodoi{10.1051/0004-6361/202659351}

\bibitem[{J.~R. Weaver {et~al.}(2022)Weaver, Tzanidakis, Toft,
  {et~al.}}]{Weaver22}
Weaver, J.~R., Tzanidakis, A., Toft, S., {et~al.} 2022, \bibinfo{title}{Ancient
  Massive Galaxies in JWST Early Release Observations and Their Challenge to
  Galaxy Formation Models,} ApJ, 942, L13

\bibitem[{J.~R. {Weaver} {et~al.}(2022){Weaver}, {Kauffmann}, {Ilbert},
  {McCracken}, {Moneti}, {Toft}, {Davidzon}, {Cimatti}, {Renzini}, {Zamorani},
  \& et~al.}]{2022ApJS..258...11W}
{Weaver}, J.~R., {Kauffmann}, O.~B., {Ilbert}, O., {et~al.} 2022,
  \bibinfo{title}{{COSMOS2020: A Panchromatic View of the Universe to z
  {\ensuremath{\sim}} 10 from Two Complementary Catalogs},} \apjs, 258, 11,
  \dodoi{10.3847/1538-4365/ac3078}

\bibitem[{J.~R. {Weaver} {et~al.}(2023){Weaver}, {Davidzon}, {Toft}, {Ilbert},
  {McCracken}, {Gould}, {Jespersen}, {Steinhardt}, {Lagos}, {Capak}, {Casey},
  {Chartab}, {Faisst}, {Hayward}, {Kartaltepe}, {Kauffmann}, {Koekemoer},
  {Kokorev}, {Laigle}, {Liu}, {Long}, {Magdis}, {McPartland}, {Milvang-Jensen},
  {Mobasher}, {Moneti}, {Peng}, {Sanders}, {Shuntov}, {Sneppen}, {Valentino},
  {Zalesky}, \& {Zamorani}}]{2023A&A...677A.184W}
{Weaver}, J.~R., {Davidzon}, I., {Toft}, S., {et~al.} 2023,
  \bibinfo{title}{{COSMOS2020: The galaxy stellar mass function. The assembly
  and star formation cessation of galaxies at 0.2< z {\ensuremath{\leq}} 7.5},}
  \aap, 677, A184, \dodoi{10.1051/0004-6361/202245581}

\bibitem[{K.~E. {Whitaker} \& R. {Bezanson}(2026){Whitaker} \&
  {Bezanson}}]{2026arXiv260612156W}
{Whitaker}, K.~E., \& {Bezanson}, R. 2026, \bibinfo{title}{{Quenching of Star
  Formation in Massive Galaxies},} arXiv e-prints, arXiv:2606.12156,
  \dodoi{10.48550/arXiv.2606.12156}

\bibitem[{R.~J. {Williams} {et~al.}(2009){Williams}, {Quadri}, {Franx}, {van
  Dokkum}, \& {Labb{\'e}}}]{Williams09}
{Williams}, R.~J., {Quadri}, R.~F., {Franx}, M., {van Dokkum}, P., \&
  {Labb{\'e}}, I. 2009, \bibinfo{title}{Detection of Quiescent Galaxies in a
  Bicolor Sequence from $z = 0-2$,} ApJ, 691, 1879,
  \dodoi{10.1088/0004-637X/691/2/1879}

\bibitem[{M. {Xiao} {et~al.}(2026){Xiao}, {Oesch}, {Bing}, {Gottumukkala},
  {Marques-Chaves}, {Brammer}, {Dessauges-Zavadsky}, {Elbaz}, {Qi}, {Amol
  Sawarkar}, {Aravena}, {B{\'e}thermin}, {Bezanson}, {Bouwens}, {Casey}, {van
  Dokkum}, {Faisst}, {Fudamoto}, {de Graaff}, {Ilbert}, {Illingworth},
  {Lagache}, {Magnelli}, {Matthee}, {Nakazato}, {Schaerer}, {Toft}, {Whitaker},
  \& {Williams}}]{2026arXiv260630802X}
{Xiao}, M., {Oesch}, P.~A., {Bing}, L., {et~al.} 2026, \bibinfo{title}{{A
  Census of the 200 Most Massive Galaxies Spectroscopically Observed with JWST
  at zspec $\sim$3-15},} arXiv e-prints, arXiv:2606.30802.
\newblock \doarXiv{2606.30802}

\bibitem[{H. {Xu} {et~al.}(2020){Xu}, {Dai}, {Huang}, {Wang}, {Cheng}, {Shao},
  {Wu}, {Yang}, {Jing}, {Sawicki}, \& {Liu}}]{Xu20}
{Xu}, H., {Dai}, Y.~S., {Huang}, J.-S., {et~al.} 2020, \bibinfo{title}{{A Large
  Massive Quiescent Galaxy Sample at z {\ensuremath{\sim}} 1.2},} \apj, 905,
  103, \dodoi{10.3847/1538-4357/abbeff}

\bibitem[{H. {Yan} {et~al.}(2004){Yan}, {Dickinson}, {Eisenhardt}, {Ferguson},
  {Grogin}, {Paolillo}, {Chary}, {Casertano}, {Stern}, {Reach}, {Moustakas}, \&
  {Fall}}]{2004ApJ...616...63Y}
{Yan}, H., {Dickinson}, M., {Eisenhardt}, P. R.~M., {et~al.} 2004,
  \bibinfo{title}{{High-Redshift Extremely Red Objects in the Hubble Space
  Telescope Ultra Deep Field Revealed by the GOODS Infrared Array Camera
  Observations},} \apj, 616, 63, \dodoi{10.1086/424898}

\bibitem[{J.-Y. {Zhang} {et~al.}(2024){Zhang}, {Lodieu}, \&
  {Mart{\'\i}n}}]{2024A&A...686A.171Z}
{Zhang}, J.-Y., {Lodieu}, N., \& {Mart{\'\i}n}, E.~L. 2024,
  \bibinfo{title}{{Reconnaissance ultracool spectra in the Euclid Deep
  Fields},} \aap, 686, A171, \dodoi{10.1051/0004-6361/202348769}

\bibitem[{M.-Y. {Zhuang} {et~al.}(2026{\natexlab{a}}){Zhuang}, {Shen}, {Li},
  {Pan}, {Hu}, {Burgasser}, {Coulter}, {Greene}, \&
  {Wang}}]{2026arXiv260304586Z}
{Zhuang}, M.-Y., {Shen}, Y., {Li}, J., {et~al.} 2026{\natexlab{a}},
  \bibinfo{title}{{NEXUS: Quick Release Notes},} arXiv e-prints,
  arXiv:2603.04586, \dodoi{10.48550/arXiv.2603.04586}

\bibitem[{M.-Y. {Zhuang} {et~al.}(2026{\natexlab{b}}){Zhuang}, {Wang}, {Sun},
  {Shen}, {Li}, {Burgasser}, {Fan}, {Greene}, {Narayan}, {Shapley}, \&
  {Yang}}]{2026ApJS..282...54Z}
{Zhuang}, M.-Y., {Wang}, F., {Sun}, F., {et~al.} 2026{\natexlab{b}},
  \bibinfo{title}{{NEXUS Early Data Release: NIRCam Imaging and WFSS
  Spectroscopy from the First (Partial) Wide Epoch},} \apjs, 282, 54,
  \dodoi{10.3847/1538-4365/ae2d05}

\end{thebibliography}
\bibliographystyle{aasjournalv7}

\appendix 

\section{NIRSpec Spectroscopic Redshifts from NEXUS}\label{NEXUS}

A small fraction of the Euclid red-galaxy sample falls within the footprint of the North ecliptic pole EXtragalactic Unified Survey (NEXUS), which obtained deep $prism$+$clear$ multi-object spectroscopy over the NEP deep field \citep{2024arXiv240812713S, 2026arXiv260304586Z, 2026ApJS..282...54Z}. The NEXUS MSA target catalogs provide spectroscopic redshifts ($z_{\rm spec}$) derived from NIRSpec prism spectra, with confidence flags $z_{\rm VI\_conf}=0$ (low), 1 (medium), and 2 (high).

We cross-match our 4,025 red-galaxy candidates with the NEXUS MSA catalogs with the highest spectroscopic confidence flag ($z_{\rm VI\_conf}=2$) using a $1\arcsec$ matching radius. Only two sources are covered by both the Euclid selection and the NEXUS MSA pointings, reflecting the small area of the NEXUS deep field ($\sim9'\times9'$) relative to the Euclid Q1 NEP footprint.

The first source (OBJECT\_ID 2683656050652016622, MSAID 16848) is a $Primary$ NEXUS target with $z_{\rm spec}=2.443$. Our EAZY photometric redshift $z_{\rm peak}=2.37$ agrees well with the spectroscopic value, with $|\Delta z|/(1+z_{\rm spec})=0.021$. This source has $\log(M_\star/M_\odot)=10.97$ and was observed in two NEXUS epochs (obs003 and obs005).

The second source (OBJECT\_ID 2683885523652410795, MSAID 17954) is a $Filler$ target with $z_{\rm spec}=1.831$. The EAZY photometric redshift $z_{\rm peak}=1.61$ differs from the spectroscopic value by $|\Delta z|/(1+z_{\rm spec})=0.078$, corresponding to $\Delta z=-0.22$. This galaxy has a lower inferred stellar mass ($\log(M_\star/M_\odot)=10.54$) and a younger best-fit SED age, which may contribute to the larger photo-$z$ offset through degeneracies between age, dust, and redshift in the SED fitting.

While only two sources in the sample have NEXUS spectroscopic coverage, both confirm that our color selection identifies galaxies at $z\sim2$, consistent with the Balmer/4000\,\AA\ break falling between the Euclid $Y$ and $J$ bands. A larger spectroscopic follow-up campaign across the full Euclid Q1 NEP field would be valuable for validating the photometric redshifts of the complete sample.

\end{document}